\documentclass[fleqn,usenatbib]{mnras}

\usepackage{newtxtext,newtxmath}

\usepackage[T1]{fontenc}
\usepackage{ae,aecompl}
\usepackage{bigints}
\usepackage{physics}

\usepackage{graphicx}	
\usepackage{amsmath}	
\usepackage{amsmath, epsfig,natbib}
\usepackage{multicol}
\usepackage{color,ulem}
\usepackage{newtxtext,newtxmath}
\definecolor{webgreen}{rgb}{0,.5,0}
\definecolor{webbrown}{rgb}{.6,0,0}
\usepackage{subfigure}

\newcommand{\kms}{\mbox{$\>{\rm km\, s^{-1}}$}}
\newcommand{\pc}{\>{\rm pc}}
\newcommand{\kpc}{\mbox{$\>{\rm kpc}$}} 

\newcommand{\kmsk}{\mbox{$\>{\rm km\, s^{-1}\, kpc^{-1}}$}}
\newcommand{\Gyr}{\mbox{$\>{\rm Gyr}$}}

\newcommand\degrees{^\circ}
\newcommand\gaia{{\it Gaia}}

\newcommand{\avg}[1]{\mbox{$\left<{#1}\right>$}}

\title[Stellar diagnostics to constrain MW's bar]{Hunt for a robust kinematic diagnostic to constrain the bar properties in the Milky Way}
\author[Pandey et al.]{Shivani Pandey,$^{1}$\thanks{E-mail: phd2501121012@iiti.ac.in}
Soumavo Ghosh,$^{1}$ \thanks{E-mail: soumavo@iiti.ac.in}
Tanisha Chanani,$^{2}$ 
Paola Di Matteo,$^{3}$
David Katz$^{3}$\\
$^1$ Department of Astronomy, Astrophysics and Space Engineering, Indian Institute of Technology Indore, India - 453552\\
$^2$ Department of Physics, Applied Science Cluster, School of Advanced Engineering, UPES, Dehradun, Uttarakhand, India - 248007\\
$^3$LIRA, Observatoire de Paris, Université PSL, Sorbonne Université, Université Paris Cité, CY Cergy Paris Université, CNRS, 92190 Meudon, France
}
 \date{Accepted XXX. Received XXX; in original form XXX}
\pubyear{2026}

\begin{document}
\nocite{*}
\label{firstpage}
\pagerange{\pageref{firstpage}--\pageref{lastpage}}
\maketitle
\begin{abstract}
The presence of a stellar bar leaves its imprint on stellar kinematics by exciting a dipole feature in the mean radial velocity field (normalised by the total stellar velocity). However, a systematic study investigating the co-evolution of bar and dipole structure is largely missing till date. Additionally, whether this dipole feature can be used as a robust kinematic diagnostic to constrain bar properties, particularly for the Milky Way, is still not well understood. Here, we investigate the bar-induced dipole feature and its associated temporal evolution by making  use of a suite of isolated $N$-body bar models and a sample of Milky Way-like barred galaxies from the TNG50 cosmological simulation. We show that, in absence of \gaia-like uncertainties and dust extinction, that the properties of the dipole (strength, length, and orientation) robustly trace the bar properties, regardless of the choice of the stellar tracer population; thereby making the dipole feature an excellent kinematic diagnostic for constraining the bar properties. When  \gaia-like uncertainties and dust extinction are included in mock datasets, the properties of the dipole get systematically over- or underestimated when compared with their true values. We checked that the majority of this effect is due to the dust extinction and the uncertainty in parallax measurement. The proposed improvement in the systematics and the parallax measurement in the upcoming \gaia\ DR4 may potentially mitigate the current limitations in using the dipole feature for constraining the bar properties in the Milky Way.
    
\end{abstract}
\section{Introduction}
\label{sec:Intro}

The Milky Way (hereafter, MW) harbours a stellar bar in its central region - it is now observationally confirmed \citep[e.g. see][]{LisztandBurton1980,Binneyetal1991,BlitzandSpergel1991,Weinberg1992,Binneyetal1997,Hammersleyetal2000,WegandGerhard2013}. Even though European Space Agency's \gaia\ mission has provided an unprecedented, holistic view of the MW by measuring the 6-D position-velocity and chemistry of $\sim 33$ million stars in the Solar Neighbourhood and beyond \citep{Katzetal2018,Drimmeletal2023}, still the properties of the MW's bar, namely, the strength, length, pattern speed ($\Omega_{\rm bar}$), and its orientation with respect to the Sun, remain largely ill-determined. One of the main reasons behind this is the extinction due to dust which has obscured our view towards the Galactic centre, especially at lower latitudes, that is, closer to the Galactic mid-plane \citep[see e.g.][]{Natafetal2013}. This, in turn, essentially restricts us from identifying the stellar bar in the density distribution (unlike the external barred galaxies) as well as measuring the properties of the MW's bar.
\par
Quantifying accurately the properties of the MW's bar has far reaching consequences. To elaborate, it will not only help us in comparing MW's bar with other external barred galaxies but also will be pivotal in constraining bar-driven secular evolution in the MW. Bars are known to be important in shaping up the secular evolution of disc galaxies by redistributing stars and reshaping metallicity distributions via radial migration \citep[e.g.][]{DiMatteoetal2013,Kubryketal2013,Halleetal2015,Khoperskovetal2020b,Haywoodetal2024}, driving vertical breathing \citep{Monarietal2015,Khachaturyantsetal2022} and bending motions \citep[e.g.][]{Khoperskovetal2019}, exciting ridge-like features in the phase-space \citep[e.g. see][]{Dehnen2000,Fragkoudietal2019,Tricketal2021}, inducing dark gaps along the bar minor axis \citep[e.g. see][]{Kimetal2016,Ghosh2024,Chattopadhyayetal2026}, impacting the structure of stellar streams in the halo \citep[e.g. see][]{Price-Whelanetal2016,Erkaletal2017,Bonacaetal2020}, and producing large-scale streaming motions in both stars and gas \citep[e.g. see][]{Athanassoula1992a,Athanassoula1992b,SellwoodandWilkinson1993}. For a comprehensive review, the reader is referred to \citet[][and references therein]{Veraetal2016}.
\par 
In the past, several dedicated efforts have been made towards measuring the MW's bar properties accurately. To elaborate, earlier study by \citet{Hammersleyetal1994}, using the star counts from the Two-Micron Galactic Survey, estimated the bar length to be $\sim 4 \kpc$. In addition, using the red clump giant (RCG) stars, \citet{Weggetal2015} measured the MW's bar length to be $\sim 5 \kpc$. However, recent study by \citet{Luceyetal2023}, employing a technique based on the maximal extent of trapped bar orbits as an estimate of bar length, estimated the bar length to be $\sim 3.5 \kpc$. It has further been shown that the bar length can be overestimated by the presence of prominent spirals \citep[e.g. see][]{Hilmietal2020,GhoshandMatteo2024,Visloskyetal2024}. Furthermore, \citet{Weggetal2015} estimated that the bar is at $\sim 28^{\degrees} - 33^{\degrees}$ with respect to the Sun. As for the bar pattern speed in the MW, earlier studies favoured a fast-short bar scenario with a larger estimated value, ranging from $\sim 50$ to $60 \kmsk$ \citep[e.g., see][]{Fux1999,Dehnen2000,Debattistaetal2002,Bissantzetal2003,Antojaetal2014}. However, later observational studies converged towards a lower estimated value ($\sim 40 \kmsk$), thereby favouring a slow-long bar scenario \citep[e.g., see][]{Sormanietal2015,Portailetal2017,Bovyetal2019,Sandersetal2019,Clarkeetal2022,Lietal2022,Luceyetal2023}. Furthermore, a recent study by \citet{Dillamoreetal2025}, using stellar streams in the velocity-space as tracers, estimated even lower values for the bar pattern speed ($\sim 31.9 \kmsk$) in the MW. As for the bar strength and shape in the MW, they still are even less well known till date.
\par 
As the scope of direct measurement of the bar properties in the MW is limited till date, an alternative approach of identifying any photometric or kinematic tracer of the bar can potentially provide a leeway to constrain the bar properties. For external galaxies, the bar-induced dark gaps are excellent proxy for constraining the strength and length of bars \citep[e.g., see][]{Kimetal2016,Aguerrietal2023,Ghosh2024,Kimetal2025,Chattopadhyayetal2026}. Furthermore, these dark gaps can be useful for constraining the bar pattern speed as these features are proposed to be photometric signature of bar resonances \citep[e.g. see][however see \citet{Ghosh2024}]{Buta2017,Krishnaraoetal2022,Aguerrietal2023}. As for the MW, the \gaia\ Data Release 3 \citep[hereafter \gaia\ DR3;][]{Drimmeletal2023} revealed the existence of a quadrupole or butterfly-like pattern in the stellar mean radial velocity ($\avg{V_R}$) field. Previous studies also reported the presence of such quadrupole pattern using the APOGEE line-of-sight velocities and the \gaia\ DR2 astrometry \citep{Bovyetal2019} and using the APOGEE line-of-sight velocities and the \gaia\ EDR3 astrometry \citep{Queirozetal2021}. Bars are known to excite such pattern in the stellar velocity field \citep[e.g.][]{Bovyetal2019,Drimmeletal2023,Ghoshetal.2025}. Recent systematic study by \citet{Ghoshetal.2025}, using a suite of idealised, $N$-body models of barred galaxies and a sample of barred MW/M31 analogues from the TNG50 cosmological simulations, demonstrated that the quadrupole feature in the mean stellar radial velocity field can serve as an excellent kinematic diagnostic to constrain the bar properties (i.e. strength, length and orientation with respect to the Sun). However, they showed that in the presence of \gaia-like uncertainties, the quadrupole properties can be overestimated by $\sim 35-45$ percent when compared with their true values. Another recent study by \citet{Zhangetal2024} used the dipole feature in the $\avg{|V_R|/V_T}$ distribution where $V_T$ is the total velocity, as a kinematic tracer to identify the stellar bar. While their simultaneous usage of low-amplitude long period variable (LA-LPV) candidates in the \gaia\ DR3 and a couple of MW-like fiducial $N$-body models showed that the dipole pattern is a significant kinematic signature of the Galactic bar, it still remains to be fully understood whether we can use the dipole feature as a robust and reliable kinematic diagnostic to constrain (some of) the properties of a bar. A directly related question would be how robustly can this dipole pattern measure the properties of MW's bar in presence of uncertainties and selection function of the \gaia\ DR3. Here, we pursue this in detail.
\par
In this work, we systematically study the reliability and robustness of the dipole pattern in the $\avg{|V_R|/V_T}$ field as a kinematic diagnostic to put constraints on bar properties. To this end, we make use of a suite of collisionless $N$-body models (having both the thin and thick discs), each of which forms a prominent bar. Additionally, we use a sample of barred galaxies, selected from the TNG50 cosmological simulation to complement this study. Within the scope of this paper, we first quantify the properties of the dipole feature, and thereafter, we systematically investigate how robustly the properties of the dipole trace the properties of the bar. In addition, we systematically compare between the dipole pattern in $\avg{|V_R|/V_T}$ and the quadrupole pattern in $\avg{V_R}$ to investigate which serves as a better kinematic diagnostic to constrain the bar properties. Lastly, we investigate how the biases and the errors in measuring parallax, proper motion, and radial velocity of stars, similar to the \gaia\ DR3, can possibly influence the measured properties of the bar when they are inferred from the properties of the dipole feature.
\par
The rest of the paper is organized as follows: Sec.~\ref{sec:simu_setup} provides a brief description of the isolated $N$-body simulations and the barred galaxies from the TNG50 suite of cosmological simulation. Sec.~\ref{sec:quadrupole_investigation} provides the details of the quantification of properties of the dipole feature, their correlation with the properties of bars as well as the comparison with the quadrupole feature in the $\avg{V_R}$. Sect.~\ref{sec:MW_bar_properties} contains the details of the influence of \gaia\ -like uncertainties on inferring the bar properties from the properties of the dipole in $\avg{|V_R|/V_T}$. Sec.~\ref{sec:conclusion} summarizes the main findings of this work.

\section{Simulated bar models}
\label{sec:simu_setup}

To achieve the scientific goal, we make use of a suite of isolated $N$-body models, comprising of two stellar discs (with varied disc geometry) and one isolated $N$-body model with three stellar discs as well as a sample of MW-like barred galaxies from the TNG50 cosmological simulation. Essentially the same suite of isolated $N$-body models and the sample of barred galaxies from the TNG50 cosmological simulation were used in \citet{Ghoshetal.2025} to study the quadrupole feature in the $\avg{V_R}$ distribution and testing its reliability in constraining bar properties. The usage of the same set of simulated barred galaxies will naturally allow us to compare directly the reliability of the dipole feature in $\avg{|V_R|/V_T}$ distribution as a kinematic diagnostic with the quadrupole feature in the $\avg{V_R}$ distribution.  This suite of isolated $N$-body models has been extensively used in understanding bar and boxy/peanut formation in presence of a thick disc component \citep[see][]{Ghoshetal.2023,Ghoshetal2024}. For details of the initial equilibrium set-up for the isolated $N$-body models, the reader is referred to \citet{Fragkoudietal.2017}, \citet{Ghoshetal.2023} and \citet{Ghoshetal.2025}. For the sake of completeness, here we briefly describe the structural properties and the initial equilibrium set-up.  

\subsection{Two-component disc models} 
\label{sec:isolated_models_twocomp}

For this work, we used a suite of 12 isolated $N$-body models, each comprising of a thin disc and a thick disc, and the two-component disc is embedded in a massive live dark matter halo. The total stellar mass is fixed to $1 \times 10^{11} M_{\odot}$ across the suite of simulations; however, the fractional stellar mass contained in the thick disc, $f_{\rm thick}$ is systematically varied from 0.1 to 0.7 (with a step-size of 0.2). Each of the thin and thick discs is modelled with a Miyamoto-Nagai profile \citep{MiyamatoandNagai1975}, having $R_{\rm d}$, $z_{\rm d}$, and $M_{\rm d}$ as the characteristic disc scale length, the scale height, and the total mass of the disc, respectively. Furthermore, we modelled the dark matter halo by a Plummer sphere \citep{Plummer1911}, having $M_{\rm dm}$ ($= 1.6 \times 10^{11} M_{\odot}$) and $R_{\rm H}$ ($= 10 \kpc$) as the total halo mass and the characteristic scale length, respectively. We used a total of $1 \times 10^6$ particles to model the stellar (thin+thick) disc while a total of $5 \times 10^5$ particles are used to model  the dark matter halo. The details of the structural parameters are given in Table.~\ref{table:key_param} (see Appendix~\ref{appen:key_param}). For further details, the reader is referred to \citet{Fragkoudietal.2017}. In addition, the bar formation epochs for each of these models are also mentioned in Table.~\ref{table:key_param} (Appendix~\ref{appen:key_param}), and are taken from \citet{Ghoshetal.2023}. Following the iterative method algorithm by \citet{Rodionovetal2009}, we obtained the initial conditions of the discs while keeping the velocity dispersion (along the radial and vertical directions) fixed and letting the density to vary until the desired equilibrium confirmation is achieved. The simulations are run using a TreeSPH code by \citet{SemelinandCombes2002} which employs a hierarchical tree method \citep{BarnesandHut1986} with opening angle $\theta = 0.7$ to compute the gravitational forces. In addition, we used a Plummer potential for softening the gravitational forces with a softening length $\epsilon = 150 \pc$. All the models are evolved for a total time of $9 \Gyr$. As for the geometric configuration of the thin+thick disc system, we considered all three possibilities (for the sake theoretical completeness), namely, the case where $R_{\rm d, thick} = R_{\rm d, thin}$ (rthickE models) as well as the cases where $R_{\rm d, thick} < R_{\rm d, thin}$ (rthickS models) and $R_{\rm d, thick} > R_{\rm d, thin}$ (rthickG models), respectively. Here, $R_{\rm d, thin}$ and $R_{\rm d, thick}$ denote the scale length for the thin and thick disc, respectively. In addition, for the sake of uniformity, we followed the nomenclature as used in \citet{Ghoshetal.2023} where each model is assigned a unique string given as `{\sc [model configuration][thick disc fraction]'}. Here, {\sc [model configuration]} denotes the corresponding thin-to-thick disc scale length configuration while {\sc [thick disc fraction]} denotes the value of $f_{\rm thick}$.

\subsection{Three-component disc model} 
\label{sec:isolated_models_threecomp}

We further made use of a higher resolution `sim6' collisionless $N$-body model, (as compared to other thin+thick models used here) which also forms a prominent bar and subsequently undergoes a vertical buckling instability to form a prominent b/p structure. This model has been extensively used in studying the bar-spiral driven chemo-dynamical evolution of Milky Way-like galaxies \citep[for details, see][]{Fragkoudietal2018,Fragkoudietal2019,Khoperskovetal2020a,Khoperskovetal2020b,Ghoshetal.2025}. The initial equilibrium model consists of a thin, an intermediate, and a thick disc, and the whole system is embedded in a massive dark matter halo. Each of these disc components is modelled with a Miyamoto-Nagai profile with $R_{\rm d}$, $z_{\rm d}$, and $M_{\rm d}$ as the characteristic disc scale length, the scale height, and the total mass of the disc whereas the dark matter halo is modelled with a Plummer sphere, having $R_{\rm H}$ ($= 21 \kpc$) and $M_{\rm dm}$ ($= 3.7 \times 10^{11} M_{\odot}$) as the characteristic scale length and the total halo mass, respectively. The details of the structural parameters are given in Table.~\ref{table:key_param} (see Appendix~\ref{appen:key_param}). The total stellar mass (thin+intermediate+thick) of the model is fixed to $\sim 8.7 \times 10^{10} M_{\odot}$. The thin disc contributes 50 percent of the total stellar mass while the intermediate and the thick disc constitute 30 percent and 20 percent of the total stellar mass, respectively. We achieved the initial equilibrium configuration using the same iterative method algorithm by \citet{Rodionovetal2009} as before. The simulations are run using a parallel MPI tree-code \citep{Khoperskovetal2014} which takes into account the adaptive spatial decomposition of particle space between nodes, and with opening angle $\theta = 0.7$ to compute the gravitational forces. We further employed a Plummer potential for softening the gravitational forces with a softening length $\epsilon = 50 \pc$. We used a total of $1.5 \times 10^7$ particles with $ 1 \times 10^7$ used for the disc, and $5 \times 10^6$ for the dark matter halo. The model is evolved for a total time of $7 \Gyr$ \citep[for further details, see][]{Fragkoudietal2019}.

\subsection{Barred MW/M31 analogues from the TNG50 simulations} 
\label{sec:tng50_models}

In this work, we also analyse the same sample of the MW and M31 analogues~\citep{Pillepichetal2024}, as used in \citet{Ghoshetal.2025},
selected from the TNG50 simulation~\citep{Nelsonetal2019a,Nelsonetal2019b, Pillepichetal2019}\footnote{\url{https://www.tng-project.org/data/milkyway+andromeda/}}. The selection criteria of MW/M31 analogues at $z = 0$ include (i) a disc-like stellar morphology; (ii) the galaxy stellar mass is in the following range: $\rm M_*(<30 kpc) = 10^{10.5-11.2}M_\odot$; (iii) the total mass of the halo host is smaller than that typical of massive groups $< 10^{13}M_\odot$; and (iv) no other galaxy with stellar mass $> 10^{10.5} M_\odot$ is within $500$~kpc distance. For further details, the reader is referred to \citet{Pillepichetal2024}. This sample consists of 55 galaxies with the most prominent bars, selected from the  parental sample of $198$ MW/M31 analogues.

\section{Quantifying bar properties via kinematic diagnostic}
\label{sec:quadrupole_investigation}

\begin{figure*}
    \centering
    \includegraphics[width=1\linewidth]{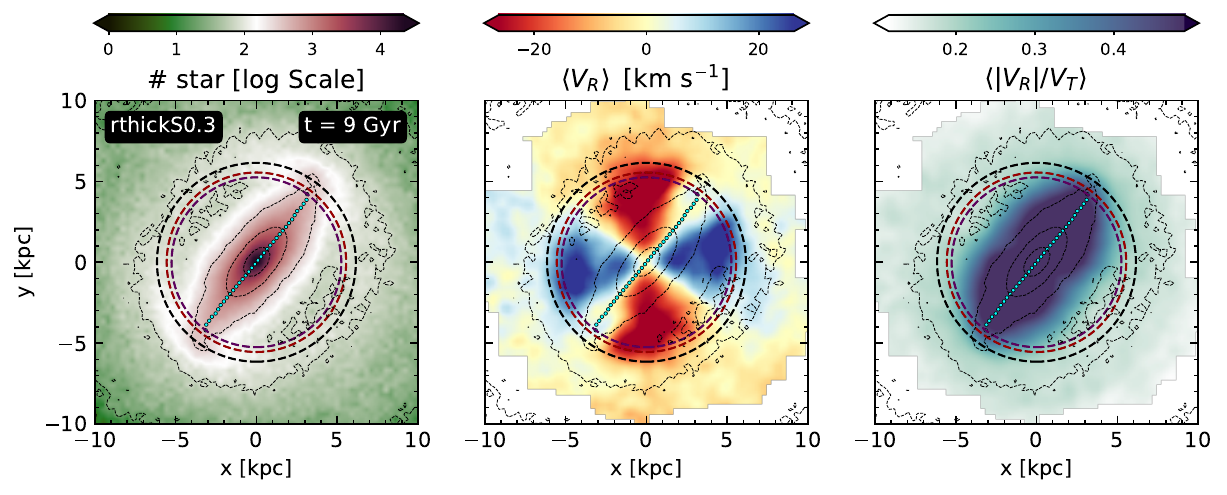}
    \caption{Distribution of the stellar density (\textit{left panel}), the mean radial velocity, $\avg{V_R}$ (\textit{middle panel}) and the ratio of the mean absolute radial velocity to the total velocity, $\avg{|V_R|/V_T}$ (\textit{right panel}), in the $(x-y)$-plane for the model rthickS0.3, at the end of the simulation ($t$ = 9 Gyr). The black dashed lines are the contours of constant stellar surface density. The purple, maroon and black dashed circle indicates the bar length, $R_{\rm bar}$, the quadrupole length, $R_{\rm quad}$ and the dipole length, $R_{\rm dipole}$ respectively. The cyan points mark the radial extent over which the phase angle of the $m$ = 2 Fourier moment ($\varphi_2$) of the stellar bar extends. For further details, see the text.}
    \label{fig:density_quad_dipole}
\end{figure*}

\begin{figure*}
    \centering
    \includegraphics[width=1\linewidth]{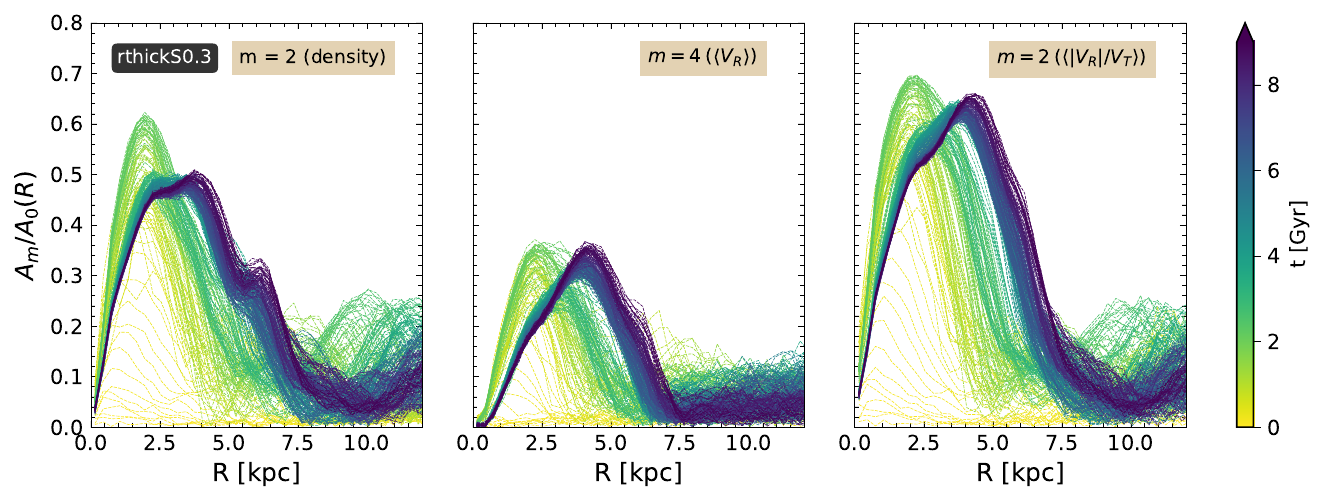}
    \caption{Radial variation of the normalized Fourier coefficients as a function of time (represented by the colour bar) for the stellar density field ($m$ = 2) (\textit{left panel}), the mean radial velocity, $\avg{V_R}$ ($m$ = 4) (\textit{middle panel}), and the ratio of the  absolute mean radial velocity to total velocity, $\avg{|V_R|/V_T}$ ($m$ = 2) (\textit{right panel}), for the rthickS0.3 model.}
    \label{fig:fourier_profile}
\end{figure*}

Fig.~\ref{fig:density_quad_dipole} shows an example of the face-on distribution of the stellar density, mean radial velocity ($\avg{V_R}$), and the ratio of the mean absolute radial velocity to the total velocity ($\avg{|V_R|/V_T}$), computed at $t = 9 \Gyr$, for the rthickS0.3 model. A well developed stellar bar dominates the central region of the model. The corresponding $\avg{V_R}$ map displays a prominent quadrupole feature, characterized by alternating regions of inward and outward radial motion arising from the streaming motion induced by the rotating stellar bar, as already shown in  \citet{Ghoshetal.2025}. In addition, the ($\avg{|V_R|/V_T}$) distribution shows a pronounced dipole morphology aligning with the spatial extent of the bar (compare left and right panels of Fig.~\ref{fig:density_quad_dipole}), in agreement with \citet{Zhangetal2024}. We checked this trend for other thin+thick models as well. We found that the existence of such a prominent dipole pattern in the ($\avg{|V_R|/V_T}$) distribution is always accompanied by a prominent bar in the density distribution, and vice versa. We note that as ($\avg{|V_R|/V_T}$) measures the relative contribution of the mean radial motion to the total stellar velocity; thereby  highlighting the regions with the strongest radial streaming of the stellar particles. This naturally explains the association of a prominent dipole pattern when a stellar bar is present.

Next, we quantify the strength, the length and the orientation of the dipole feature in ($\avg{|V_R|/V_T}$) distribution. To this end, we performed Fourier decomposition of  ($\avg{|V_R|/V_T}$) distribution by using 
\begin{equation}
\label{eq:fourier}
    A_2/A_0\left(\avg{|V_R|/V_T})\right)=\frac{\Sigma_j m_j|V_{{\rm R},j}|/V_{{\rm T},j}e^{i2\phi_j}}{\Sigma_j m_j|V_{{\rm R},j}|/V_{{\rm T},j}}\,,
\end{equation}
\noindent where ($|V_{{\rm R},j}|/V_{{\rm T},j}$) denotes the value of the ratio of the absolute radial velocity to the total velocity of the $j^{\rm th}$ particle, $m_j$ is the mass of the $j^{\rm th}$ particle, and $\phi_j$ is the corresponding azimuthal angle. Furthermore, to investigate whether the dipole feature in  ($\avg{|V_R|/V_T}$) can be treated as a reliable tracer for the  properties of bar, we included the measurement of bar properties for these thin+thick and the sim6 models as well as the selected barred MW/M31 bar analogues, from \citet{Ghoshetal.2023} and \citet{Ghoshetal.2025}. Similarly, to compare with the quadrupole feature in $\left(\avg{V_R}\right)$, we further included the measured quadrupole properties for these models considered here, from \citet{Ghoshetal.2025}. For a detailed description of the Fourier decomposition of density and $\left(\avg{V_R}\right)$ distributions, the reader is referred to \citet{Ghoshetal.2023} and \citet{Ghoshetal.2025}, respectively. Fig.~\ref{fig:fourier_profile} shows the radial variations of the $m=2$ Fourier amplitudes for the $\left(\avg{|V_R|/V_T}\right)$ (see right panel of Fig.~\ref{fig:fourier_profile}) distribution at different timesteps for the model rthickS0.3, obtained by using Eq.~\ref{eq:fourier}. For comparison, we further showed the radial variations of the $m=2$ Fourier amplitudes of the density (see left panel of Fig.~\ref{fig:fourier_profile}) as well as the $m=4$ Fourier amplitudes of the  $\left(\avg{V_R}\right)$ distribution (see middle panel of Fig.~\ref{fig:fourier_profile}), at different times, for the same thin+thick model. A mere visual inspection reveals that, at initial times (when no bar is formed), the values of $A_2/A_0$ for the  $\avg{|V_R|/V_T}$ distribution remains less than 0.1. However, when the bar forms and starts to grow rapidly, the corresponding values of $A_2/A_0$ for the $\avg{|V_R|/V_T}$ distribution also shows a sharp increase in the central region (encompassing the bar). By the end of the simulation run ($t = 9 \Gyr$), the corresponding values of $A_2/A_0$ for the $\avg{|V_R|/V_T}$ distribution remains quite large ($\sim 0.6$). We checked this for other thin+thick models as well where we found a similar trend holds true irrespective of the $f_{\rm thick}$ values and disc geometry.

\subsection{Correlation between strength of the bar and the kinematic diagnostics}
\label{sec:correlation_properties_strength}

At time $t$, we define the strength of the dipole, $S_{\rm dipole}$ as the peak value of the $m$ = 2 Fourier amplitude ($A_2/A_0\left(\avg{|V_R|/V_T}\right)$) of the $\avg{|V_R|/V_T}$ distribution. In Appendix~\ref{appen:dipole_temporal}, we show the temporal evolution of the dipole strength, calculated separately for thin, thick and total disc particles, for all 12 thin+thick models considered here (see Fig.~\ref{fig:Sdipole}). As shown in Fig.~\ref{fig:Sdipole}, the temporal evolution of  $S_{\rm dipole}$ displays an initial, rapid growth phase, followed by a relatively smooth growth and finally settling to a (almost) constant value. We further note that for each of these models, the strength of the dipole is stronger in the thin disc component than the thick disc. Several past studies showed that the thin disc stars constitute a stronger bar as compared to the thick disc as they are the kinematically-colder component and are also more susceptible to the non-axisymmetric perturbations \citep{Debattistaetal.2017,Fragkoudietal.2017,Ghoshetal.2023}. This naturally explains a stronger dipole feature in the $\avg{|V_R|/V_T}$ distribution when only thin disc stars are considered. We check that these trends remain valid for all thin+thick models, regardless of their different geometric configuration and varying $f_{\rm thick}$ values.
\par
%

\begin{figure*}
    \centering
    \includegraphics[width=1\linewidth]{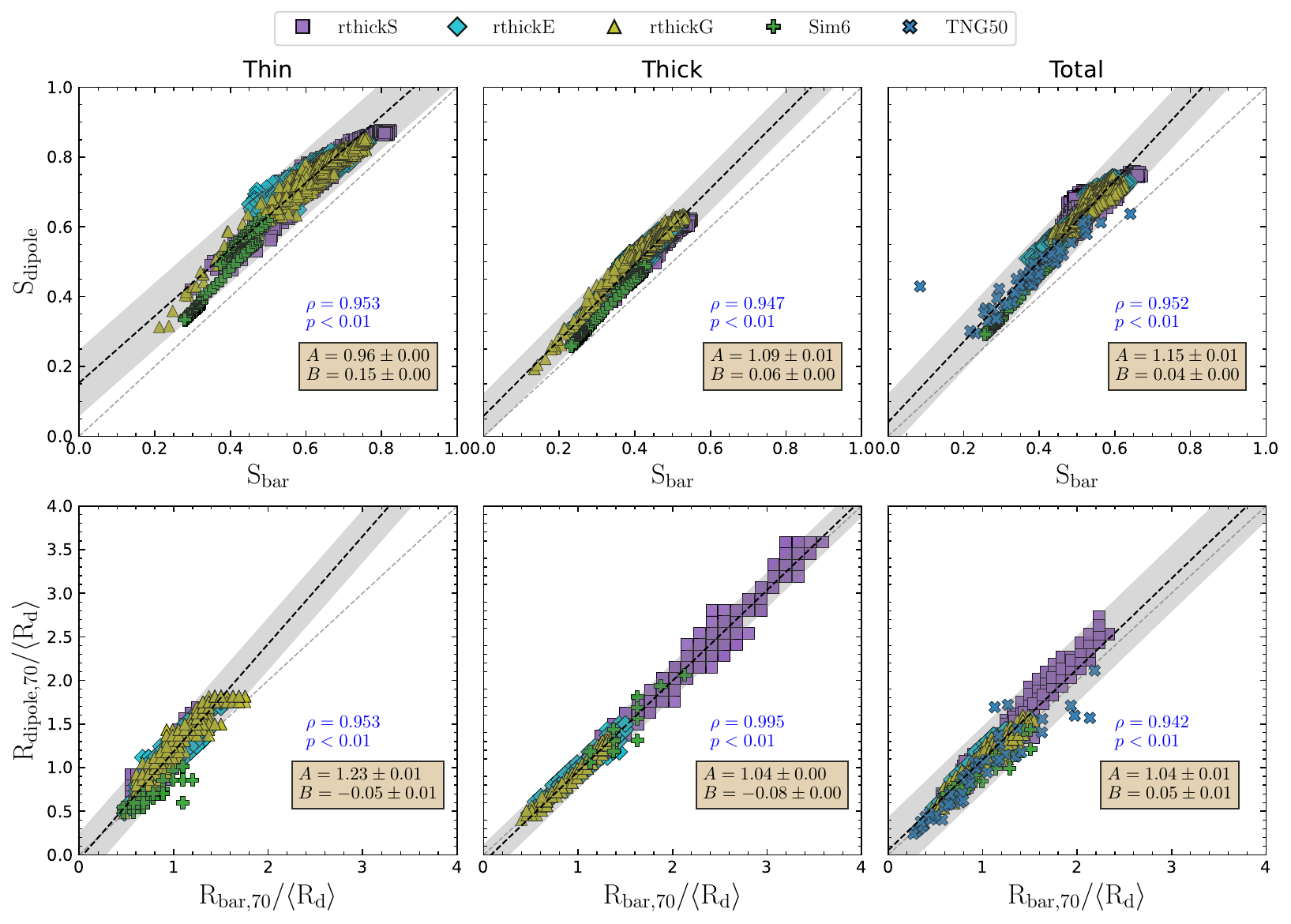}
    \caption{Correlation between the bar strength, $S_{\rm bar}$ and the strength of the dipole, $S_{\rm dipole}$  (\textit{top panels}) as well as the correlation between the length of the bar, $R_{\rm bar}$ and the length of the dipole $R_{\rm dipole}$ (\textit{bottom panels}), normalised with the average disc scale length, $\langle R_d\rangle$, for all thin+thick models, the sim6 model and the selected barred MW/M31 analogues from the TNG50 cosmological simulations. The \textit{left} and \textit{middle} panels show for the thin and thick disc stellar particles while the \textit{right} panel shows for the total stelar particles, respectively. The black dashed line represents the best fit straight line of the form $Y = AX + B$, while the grey shaded region denotes a 5-$\sigma$ scatter around the fit. The dotted straight line denotes the 1:1 correspondence. The Pearson correlation coefficient, $\rho$ is quoted in each case.}
    \label{fig:bar_dipole_SR}
\end{figure*}

Next, we investigate whether the strength of dipole feature, $S_{\rm dipole}$ bears any correlation with the bar strength. To this end, we define the strength of the bar, $S_{\rm bar}$, as the peak value of the $m$ = 2 Fourier coefficient ($A_2/A_0$). The bar strengths are taken from \citet{Ghoshetal.2023} and \citet{Ghoshetal.2025}. The corresponding distribution of $S_{\rm bar}$ and $S_{\rm dipole}$, for all thin+thick models, the sim6 model, and the barred MW/M31 analogues is shown in Fig.~\ref{fig:bar_dipole_SR} (see the top right panel). In addition, to compute the correlation between these two quantities, we calculated the Pearson correlation coefficient, $\rho$, which is found to be greater than $0.75$; thereby implying a strong positive correlation between $S_{\rm bar}$ and $S_{\rm dipole}$. Furthermore, we fitted a straight line of the form $\rm{S_{dipole} = AS_{bar}+B}$ to all the points in the ($S_{\rm bar}-S_{\rm dipole}$)-plane. We found the best-fit slope is around $1.15\pm 0.01$, with (almost) all points falling within the $5-\sigma$ scatter around the best-fit straight line. This clearly demonstrates a well-defined linear relation between the strength of the bar and the dipole pattern in $\avg{|V_R|/V_T}$ distribution. As shown in Fig.~\ref{fig:Sdipole}, the dipole feature is stronger in thin disc stars than the one in thick disc stars. Therefore, one might wonder whether the correlation between $S_{\rm bar}$ and $S_{\rm dipole}$ depends on the selected stellar population (with varying degree of kinematic coldness). To this end, we calculated the values of $S_{\rm dipole}$, separately for thin and thick disc stars. The values of $S_{\rm bar}$, computed separately for thin and thick disc stars, are taken from \citet{Ghoshetal.2023}. The corresponding correlations between $S_{\rm bar}$ and $S_{\rm dipole}$, computed separately for the thin and thick disc stars are also shown in Fig.~\ref{fig:bar_dipole_SR} (see the top left and middle panels). Evidently, the quantities, namely, $S_{\rm bar}$ and $S_{\rm dipole}$ remain strongly correlated ($\rho > 0. 75$) regardless of the stellar population (kinematically-cold or hot) considered. As for the best-fit straight line, the best-fit slope (A) varies within $15-20 \%$ when compared with the best-fit slope obtained using all stellar particles. This demonstrates that the strength of the dipole, $S_{\rm dipole}$ can be treated as a robust kinematic diagnostic to constrain the value of $S_{\rm bar}$.

\subsection{Correlation between extent of the bar and the kinematic diagnostics}
\label{sec:correlation_properties_length}

Next, we investigate whether the extent of the dipole pattern can be used as a robust kinematic diagnostic to constrain the bar length, $R_{\rm bar}$. We point out that the dipole pattern in the $\avg{|V_R|/V_T}$ distribution is rather a continuous structure, similar to an $m=2$ bar in the density distribution and an $m=4$ quadrupole pattern in the $\avg{V_R}$ distribution. Therefore, the lengths of these features essentially depend on the specific definition used. For a detailed exposition on bar length measurement, the reader is referred to the recent work of \citet{GhoshandMatteo2024}. Since we are looking for a robust and reliable kinematic estimator for the bar length, one has to be careful in defining the extents of these kinematic features. In \citet{Ghoshetal.2025}, the quadrupole extent was defined as the radial location whether the $m=4$ Fourier amplitude (for the $\avg{V_R}$ distribution) falls off to 70 percent of its peak value. Here, we carry out a more systematic study of the extent of dipole feature in the $\avg{|V_R|/V_T}$ distribution as well as the quadrupole feature in the $\avg{V_R}$ distribution while using a set of different definitions for their extents.
\par
To achieve that, at each timestep, the radial extent of the bar and the kinematic signatures (quadrupole or dipole) is characterized using several definitions \citep[similar to][]{GhoshandMatteo2024} based on their corresponding Fourier profiles. In this work, we employed four different estimators for the radial extent, namely,
\begin{itemize}
\renewcommand\labelitemi{--}
    \item $R_{\rm X,peak}$: the radial extent where the amplitude of the Fourier moment ($A_{\rm m}/A_0$) attains the maximum value.
    \item $R_{\rm X,70}$: the radial extent where the amplitude of the Fourier moment ($A_{\rm m}/A_0$) drops to 70 percent of the maximum value.
    \item $R_{\rm X,50}$: the radial extent where the amplitude of the Fourier moment ($A_{\rm m}/A_0$) drops to 50 percent of the maximum value.
    \item $R_{\rm X,\varphi_m}$: the radial extent within which the phase angle of the Fourier moment ($\varphi_{\rm m}$) remains constant within a tolerance of $5^\circ - 8^\circ$.
\end{itemize}
\noindent Here, ${\rm X}$ denotes the quantity for which the calculation is being carried out, i.e. the bar, quadrupole or the dipole. Furthermore, for a uniform comparison, we normalise the extents (of bar, quadrupole, and dipole) by the average disc scale length, $\langle R_{\rm d}\rangle$ defined as \citep[for details, see][]{Ghoshetal.2023}
\begin{equation}
\label{eq:scale_length_normalization}
    \langle R_{\rm d}\rangle=\frac{M_{\rm d,thin}R_{\rm d,thin}+M_{\rm d,thick}R_{\rm d,thick}}{M_{\rm d,thin}+M_{\rm d,thick}}\,,
\end{equation}
\noindent where $M_{d,j}$ corresponds to the stellar mass and the $R_{d,j}$ corresponds to the scale length of the $j^{\rm th}$ ($j=$ thin, thick disc) disc component. The calculated values of $\langle R_{\rm d}\rangle$ for the thin+thick models as well as for the sim6 model are taken from \citet{Ghoshetal.2023} and \citet{Ghoshetal.2025}. The disc scale lengths for the selected barred MW/M31 analogues are adopted from \citet{Pillepichetal2024}. The corresponding correlation study among different length estimators for both the quadrupole and the dipole features are shown in Appendix.~\ref{appen:length_estimators_length}. We found that, of all four different definitions for the extent estimators, $R_{\rm X,70}$ serves as a more robust proxy, and this holds true for both the dipole and the quadrupole features. Therefore, in the subsequent sections, we will use the definition of $R_{\rm X,70}$ to measure the extent of the dipole in $\avg{|V_R|/V_T}$ and the quadrupole in $\langle R_{\rm d}\rangle$ (however, see sec.~\ref{sec:influence_of_spirals}).

Fig.~\ref{fig:bar_dipole_SR} (bottom panels) investigates the correlation between the bar length and the extent of the dipole ($R_{\rm dipole,70}$), both normalized by the average disc scale length, $\langle R_{\rm d}\rangle$. The corresponding Pearson correlation coefficient, $\rho$ is found to be $\sim 0.94$; thereby denoting a strong positive correlation between $R_{\rm bar,70}$ and $R_{\rm dipole,70}$ (see bottom right panel in Fig.~\ref{fig:bar_dipole_SR}). In addition, we fitted a straight line of the form $Y=AX+B$ to all the points in the ($R_{\rm bar}-R_{\rm dipole}$)-plane (normalized with $\langle R_{\rm d}\rangle$). We found the best-fit slope (A) is $\sim 1.04$ (with almost all the points lying within the $5-\sigma$ scatter); thereby demonstrating a prominent linear relationship between $R_{\rm bar,70}$ and $R_{\rm dipole,70}$. Furthermore, to check the dependency (if any) of these trends on the assumed stellar tracer population (i.e. thin and thick disc stars), we recomputed the values of $R_{\rm bar,70}$ and $R_{\rm dipole,70}$, separately for the thin and thick disc stars. The corresponding correlations between $R_{\rm bar,70}$ and $R_{\rm dipole,70}$ are also shown in Fig.~\ref{fig:bar_dipole_SR} (bottom left and middle panels). In both cases, we found a strong positive correlation ($\rho > 0.75$) between $R_{\rm bar,70}$ and $R_{\rm dipole,70}$, regardless of the stellar tracer population chosen. In addition, we fitted a straight line (of the form $Y = AX+B$) to points in the ($R_{\rm bar}-R_{\rm dipole}$)-plane, separately for the thin and thick disc stars. The resulting values of best-fit slope(A) are 1.23 and 1.04 for the thin and thick disc cases, respectively. In essence, the best-fit slope of the straight line remains unchanged within $\sim 15-20$ percent when compared with that for the total disc star case. Therefore, we found that the properties of the dipole feature in the $\langle|V_{\rm R}|/V_{\rm T}\rangle$ distribution, namely, the strength and the extent can be used as a robust kinematic indicator for the strength and the length of the $m=2$ bar in the density distribution, in absence of any bias and uncertainty in the $6$-D phase-space information.

\subsection{Correlation between orientation of the dipole and the bar}
\label{sec:correlation_properties_orientation}

\begin{figure*}
    \centering
    \includegraphics[width=1\linewidth]{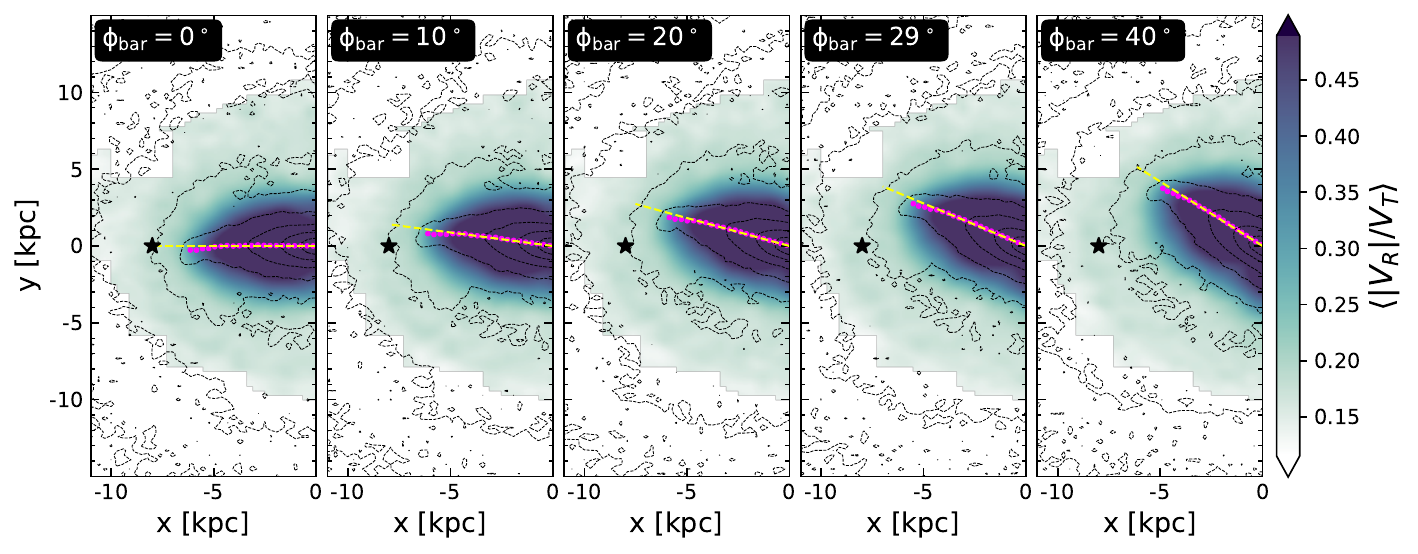}
    \caption{Distribution of the ratio of the mean absolute radial velocity to the total velocity, $\avg{|V_R|/V_T}$ in the $(x-y)$ plane, calculated at $t$ = 9 Gyr for the model rthickS0.3, with the bar placed at different viewing angles with respect to a hypothetical observer (denoted as star) at a Solar-like position which corresponds to $R$ = -8 kpc, $\phi$ = 0$^\circ$, $z$ = 0. The magenta dots in each sub-panel denote the variation of the phase-angle of the $m$ = 2 Fourier coefficient ($\varphi_2$) , computed from the distribution of $\avg{|V_R|/V_T}$ . The dashed yellow straight line denotes the ‘true’ bar angle.}
    \label{fig:half_extent}
\end{figure*}

\begin{figure}
    \centering
    \includegraphics[width=1\linewidth]{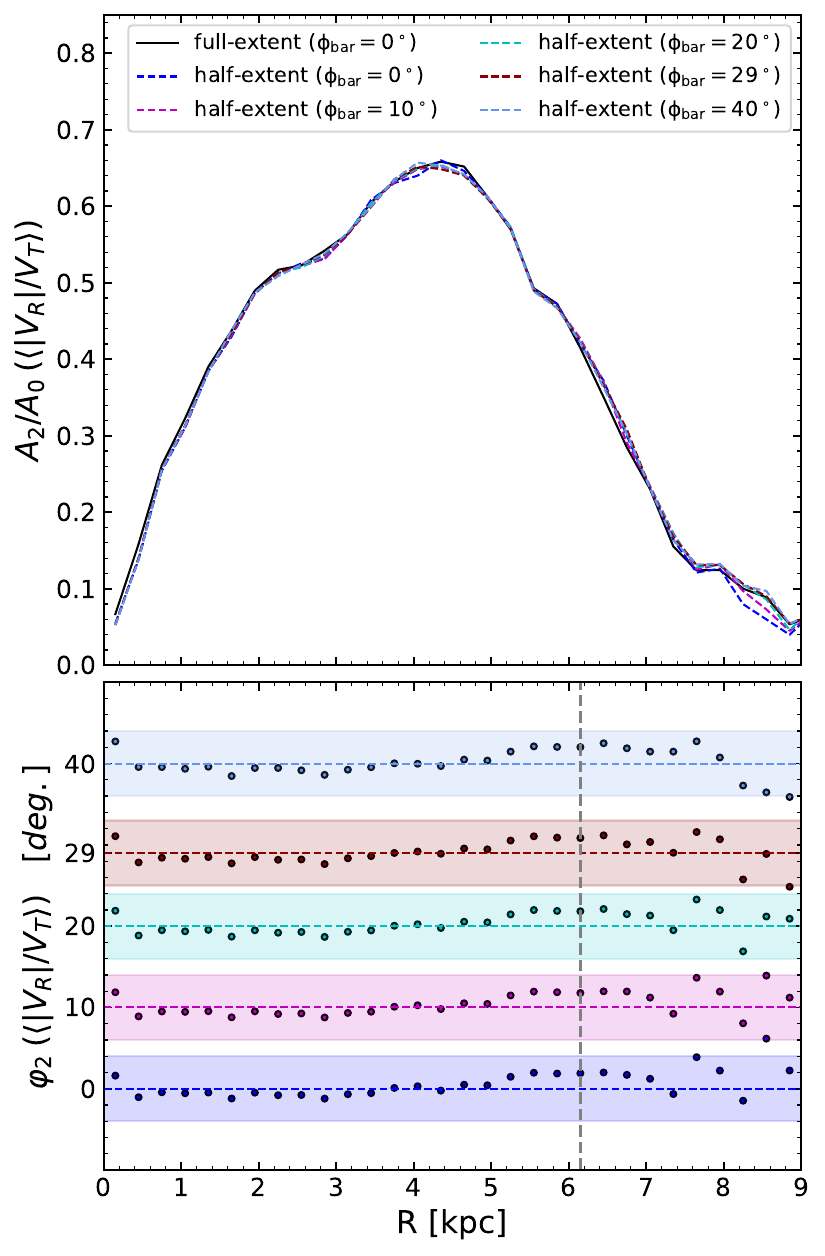}
    \caption{\textit{Top panel}: Radial variation of the amplitude of the $m$ = 2 Fourier moment of the ratio of the mean absolute radial velocity to the total velocity, $\avg{|V_R|/V_T}$, calculated at $t$ = 9 Gyr for the model rthickS0.3, while putting the bar at different orientations (see the legend). \textit{Bottom panel:} radial variation of the corresponding phase-angle ($\varphi_2$) of $m$ = 2 Fourier moment of the ratio of the mean absolute radial velocity to the total velocity, $\avg{|V_R|/V_T}$. The points denoting the radial variation computed from $\avg{|V_R|/V_T}$ while the horizontal lines denote the corresponding true bar orientation, and the shaded region around the true value denotes a 8$^\circ$ scatter. `Half-extent’ refers to the case where particles falling only in the negative half ($x \: \leq$ 0) are considered while computing the Fourier moments. The vertical dash-dotted black line denotes the length of the dipole ($R_{\rm dipole}$ = 6.2 kpc).}
    \label{fig:half_extent_fourier}
\end{figure}

The Fourier decomposition of the $\avg{|V_R|/V_T}$ distribution (Eq.~\ref{eq:fourier})  not only provides the amplitude of the $m=2$ dipole feature which in turn is used to determine its strength and extent (as shown in the previous sections), but also provides the phase-angle ($\varphi_ m$) which characterises the orientation of the $m=2$ dipole feature. A visual inspection of Fig.~\ref{fig:density_quad_dipole} reveals that the phase angle of the dipole in the $\avg{|V_R|/V_T}$ field closely follows the orientation of the stellar bar. Here, we investigate this in further detail.
\par
We note that our position within the Galactic disc introduces inherent limitations in observing the Milky Way. The stellar velocity field towards the far side of the Galactic centre is strongly obscured by observational limitations \citep{Bland-Hawthornetal.2016} such as crowding, extinction and the spatially varying completeness of the \textit{Gaia} catalogue \citep{Everalletal.2022,Cantat-Gaudin2023,GaiaCollaboration2023}. It therefore becomes important to assess whether the orientation of the dipole structure can be recovered when only a partial view of the velocity field is available to us. To investigate this, we constructed the $\avg{|V_R|/V_T}$ map in the $(x-y)$-plane, using the snapshot corresponding to $t = 9 \Gyr$ of the rthickS0.3 model and by only considering the stars with galactocentric $x \leq 0$; thereby mimicking a situation revealed by the \gaia\ DR3 observations. Furthermore, to test the robustness of the orientation of the dipole feature, we placed the stellar bar at different angles with respect to a hypothetical observer at a solar position  ($R = -8 \kpc$, $\phi = 0^\circ$, and $z$ = 0). This is shown in Fig.~\ref{fig:half_extent}. Next, we recomputed the amplitude and the phase-angle of the $m=2$ dipole feature (using Eq.~\ref{eq:fourier}) while using only the half-extent (i.e. using particles with $x \leq 0$) and for different configurations (i.e. with varying bar orientation). This is shown in Fig.~\ref{fig:half_extent_fourier}. As seen evidently, despite the substantial reduction in spatial coverage, the amplitude of the dipole is recovered remarkably well across the range of bar orientations considered with the recovered amplitude (and the associated radial variations) closely following the one obtained using all the stellar particles. More importantly, the phase of the $m$ = 2 Fourier component of the $\avg{|V_R|/V_T}$ distribution, $\varphi_2$, recovers the orientation of the bar, even for the relatively larger bar orientations ($\phi$ $\geq$ 20$^\circ$). This demonstrates that the dipole pattern and its orientation can be recovered even when positive-half (i.e $R \geq 0$) of the galactic disc is considered; thereby highlighting the potential of the $\avg{|V_R|/V_T}$ diagnostic for tracing the orientation of the galactic bar from a solar-like vantage point and with the far end of the galactic centre obscured to the observer due to observational limitations. This is in contrast with the quadrupole in $\avg{V_R}$ where the phase angle of the $m=4$ quadrupole fails to trace the bar orientation accurately for larger bar viewing angles \citep[for details, see][]{Ghoshetal.2025}.

\subsection{Influence of spiral arms in measuring the dipole extent}
\label{sec:influence_of_spirals}

\begin{figure*}
    \centering
    \includegraphics[width=\linewidth]{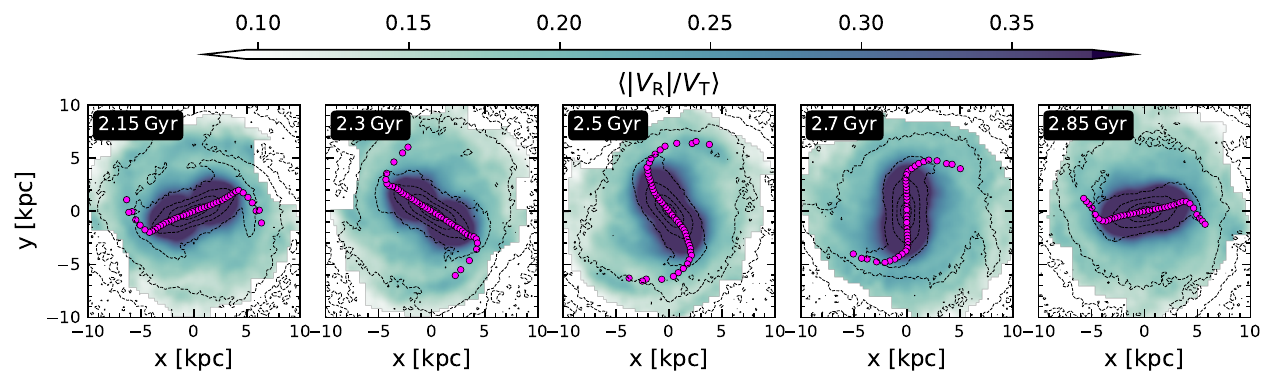}
    \caption{Distribution of the $\avg{|V_R|/V_T}$ field in the (x-y) plane, computed at different times for the rthickS0.3 model when the disc harbours both a prominent bar and spirals. Black dashed lines denote the lines of constant density contours. The magenta points denote the phase angle of the $m$ = 2 Fourier moment ($\varphi_2$) of the dipole up to 1.5 times of the $\rm{R_{dipole,70}}$. Within the bar region, $\varphi_2$ remains constant and in the presence of prominent spirals $\varphi_2$ shows characteristic modulation in the outer disc region.}
    \label{fig:dipole_spirals}
\end{figure*}

In previous sections, we demonstrated that the properties (strength, length, and orientation) of the dipole in the $\avg{|V_R|/V_T}$ distribution closely track the corresponding properties of the bar. Next,  we turn to another important aspect of this investigation, namely, the possible contamination from the spiral structure. Apart from a central stellar bar, the MW harbours other non-axisymmetric features, such as spiral arms \citep[see][]{Oortetal.1958,Georgelin&Georgelin1976,Churchwelletal.2009,Reidetal.2014}, which also leave their fingerprints on the stellar kinematics. To elaborate, the existence of spirals often overestimates the bar length \citep[e.g. see][]{Hilmietal2020,GhoshandMatteo2024} as well as the extent of the quadrupole feature in the  $\avg{V_R}$ distribution \citep[e.g. see][]{Visloskyetal2024,Ghoshetal.2025}. As advocated in \citet{GhoshandMatteo2024} and \citet{Ghoshetal.2025}, one approach to mitigate this issue is to use the constancy of the corresponding phase angle, and use the radial extent of this constancy as the definition for the extent of the feature (i.e. bar or quadrupole). In this context, one might wonder whether the existence of spirals cast any effect on the robustness of the extent estimation of the $m=2$ dipole pattern in the $\avg{|V_R|/V_T}$ distribution. We investigate this in further detail.

Fig.~\ref{fig:dipole_spirals} shows the distribution of k$\avg{|V_R|/V_T}$ in the $(x-y)$-plane, computed at different times for the model rthickS0.3. We mention that this thin+thick model harbours prominent bar+spirals morphology at these selected epochs. A mere visual inspection shows that the strongest $\avg{|V_R|/V_T}$ signal is concentrated predominantly in the bar region, while the spiral features are less prominent. The magenta points in Fig.~ \ref{fig:dipole_spirals}, which trace the phase of the $m$=2 Fourier coefficient of the dipole feature, provide a clearer distinction between the bar and spiral regions. The phase remains approximately constant within the central bar region, with variations of only $\sim 5^\circ - 8^\circ$, and starts to vary systematically beyond the bar region, where it follows the spiral structure. This behaviour indicates that the approximately constant phase region should provide a more accurate estimate of the spatial extent of the dipole while minimising the contamination from the spirals. To investigate this, we compared the values of $\rm{R_{dipole,\varphi_2}}$ and $R_{\rm dipole,70}$, at different times for the model rthickS0.3 (also see Fig.~\ref{fig:dipole_lengths} in Appendix~\ref{appen:length_estimators_length}). We found that indeed the presence of spirals can result in the overestimation of the dipole extent by $\sim 20$ percent. We checked other thin+thick models considered here, and found a similar level of overestimation of the extent of the dipole feature in presence of spirals.

\section{Implication on constraining the MW's bar properties from kinematic diagnostic}
\label{sec:MW_bar_properties}

In the previous sections we demonstrated that the dipole pattern in the $\avg{|V_R|/V_T}$ distribution serves as a robust kinematic diagnostic to track the bar properties (i.e. strength, length, and orientation). However, we point out that we used a suite of thin+thick models as well as a sample of barred MW/M31 analogues selected from the TNG50 cosmological simulations. In order to check the reliability and robustness of the dipole feature as a kinematic diagnostic, one has to investigate how this kinematic diagnostic performs in the presence of dust extinction and \gaia-like biases for the Milky Way. We pursue this here in detail.

\subsection{Sample selection from Gaia DR3 and creating Gaia-like mock datasets}
\label{sec:MW_dataset}

\begin{figure*}
    \centering
    \includegraphics[width=0.9\linewidth]{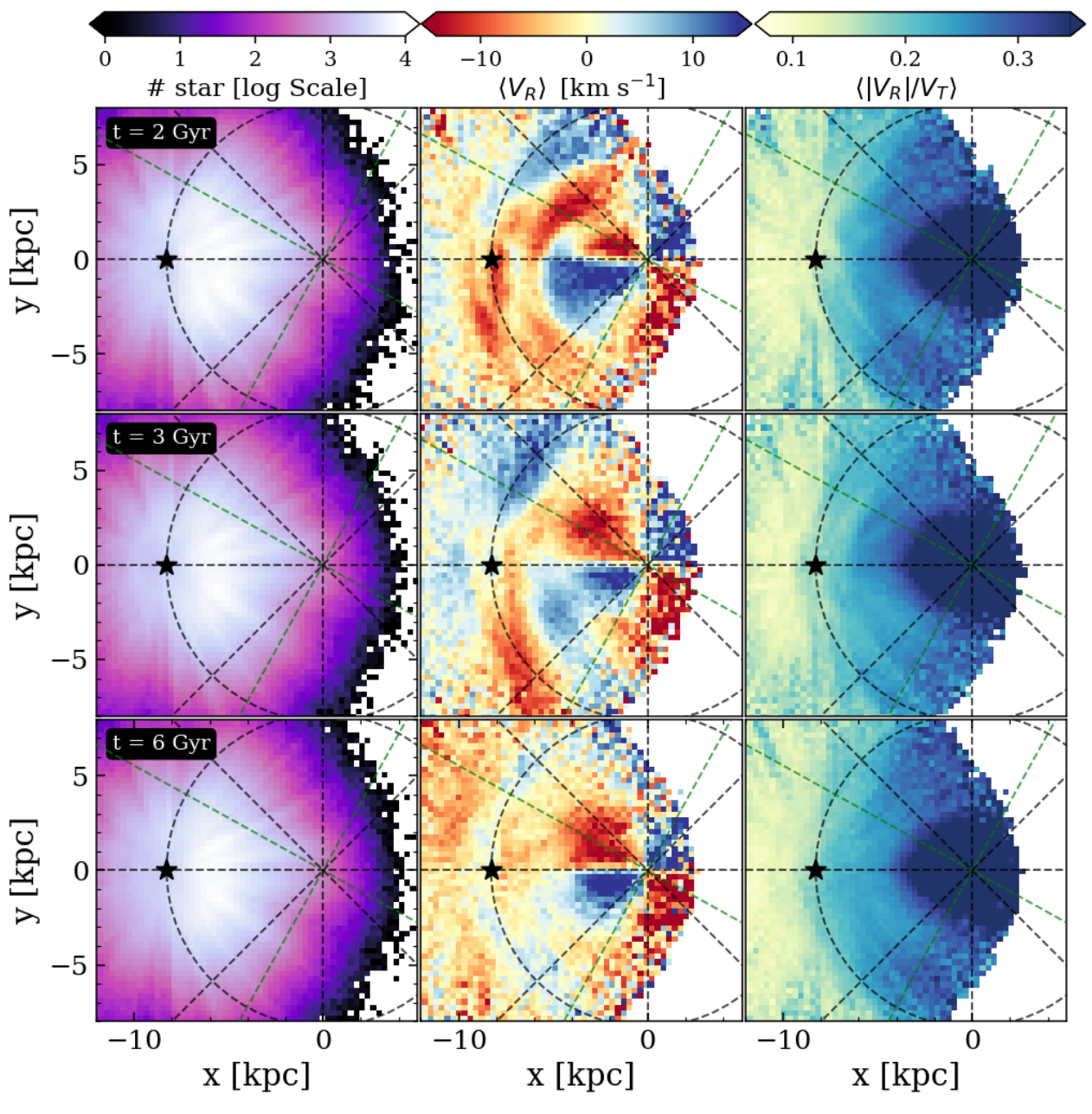}
    \caption{Face-on stellar and kinematic maps of the Gaia-like mocks of the sim6 models at three different times ($2$, $3$ and $6$ Gyr). The \textit{left panels} show the stellar surface density, the \textit{middle panels} show the mean radial velocity, $\avg{V_R}$, and the \textit{right panels} show ratio of the mean absolute radial velocity to the total velocity, $\avg{|V_R|/V_T}$. The black star marks a hypothetical observer at a Solar-like position which corresponds to $R=-8.277$ kpc, $\phi$ = 0$^\circ$, $z$ = 0 while the Galactic center is located at ($x$,$y$) = ($0$,$0$). Dashed circle indicates the constant Galactocentric radii and dashed radial lines mark fixed azimuthal directions whereas the green lines correspond to the major and minor axis of the bar, angled at 28$^\circ$.}
    \label{fig:sim6mocks}
\end{figure*}

For this work, we made use of the sample of RGB stars from the \gaia\ DR3 as used in \citet{Ghoshetal.2025}. The details of sample selection as well as creating the \gaia-like mock datasets are given in \citet{Ghoshetal.2025}. Here, for the sake of completeness, we briefly mention the sample selection criteria and the construction of mock datasets while mimicking the \gaia-like uncertainties and the effect of dust extinction.
\par
The sample of RGB stars from the \gaia\ DR3 are chosen using the following criteria, namely, by selecting stars with $3000\,\mathrm{K} < T_\mathrm{eff} < 5500\,\mathrm{K}$ and $\log g < 3.0$ - a set of criteria broadly similar to \citet{Drimmeletal2023}. We further employed the following quality cuts, namely, (i) apparent magnitudes within the brightness limits $5 < G < 15.5$ that have high fidelity astrometric solutions ($\texttt{fidelity\_v2}>0.5$) (ii) $\texttt{radial\_velocity\_error} < 20\ \kms$, and (iii) $\varpi/\sigma_\varpi > 5$. Further, we augmented this sample with extinction $E$ using the all-sky extinction map from \cite{Zhang2025}. Next, the positions and velocities of the stars are transformed to Galactocentric coordinates using the \texttt{astropy.coordinates} module \citep{astropy22} where we used $z_{\odot}=20.8\pc$ \citep{Bennett19}, $R_{\odot}=8.277 \kpc$, and $v_\odot=(9.3\kms,251.5\kms,8.59\kms)$ \citep{Gravity22}. The final selected sample contains 5,667,443 stars. For further details, the reader is referred to \citet{Ghoshetal.2025}.
\par 
For generating the \gaia-like mock datasets, we made use of the higher-resolution simulation model sim6. First, we chose a few snapshots with varying bar strengths (i.e. stronger bar to weaker bar). Next, for each of these snapshots, we placed a hypothetical observer at a Solar-like position at $(-R_{\odot}, 0, z_{\odot})$, and oriented the bar at an angle of $\phi_{\rm bar} = 28\degrees$ (with respect to the observer); thereby mimicking the qualitative behaviour of a sample of RGB stars in \gaia\ DR3. As for the modeling of errors in measured parallax, radial velocity, and proper motion, first we randomly chose the observational errors for each simulated star  from randomly chosen stars in the \gaia\ DR3 sample with apparent magnitude $G > 15$. The chosen apparent magnitude threshold ensures that we do not select any star from the \gaia\ DR3 for which the effect of observational errors is significant and they reside further away \citep[for further details, see][]{Ghoshetal.2025}. Next, we simulated the observed values of parallax, radial velocity, and proper motion by adding errors (modelled as a Normal distribution) to the true values, with standard deviations as determined above: $X_\mathrm{observed}\sim \mathcal{N}(\mu=X_\mathrm{true}, \sigma^2=X_\mathrm{error}^2)$, where $X$ denotes an observable quantity. We repeated the above-mentioned process ten times so as to end up with a comparable number of particles as is in the \gaia\ dataset. The corresponding density, mean radial velocity ($\avg{V_R}$), and mean absolute radial velocity to the total velocity ($\avg{|V_R|/V_T}$), calculated from the mock datasets are shown in Fig.~\ref{fig:sim6mocks}. We note that at $t =2$ and $3 \Gyr$, the bar is quite strong while for $t = 6 \Gyr$, bar becomes a bit weaker; thereby allowing us to investigate the robustness and reliability of the dipole feature as a kinematic diagnostic for diverse bar strengths. This is particularly useful as we do not have any a priori knowledge of bar strength in the MW.

\subsection{Kinematic diagnostic from the Gaia-like mock datasets}
\label{sec:gaia_like_testing}

\begin{figure}
    \centering
    \includegraphics[width=1\linewidth]{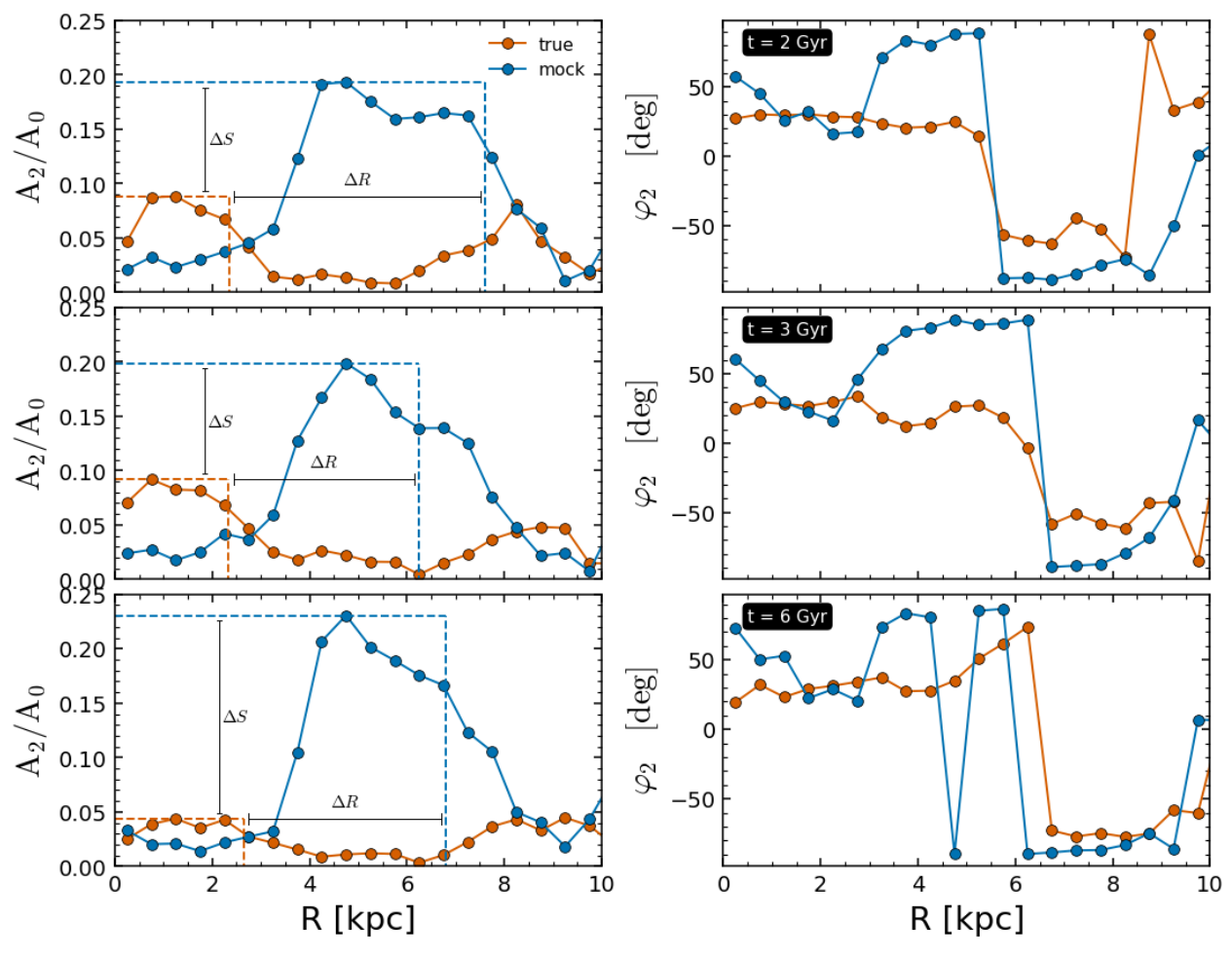}
    \caption{Radial variation of the normalized $m$ = 2 Fourier coefficients \textit{(left panels)} and the phase angle, $\varphi_2$ \textit{(right panels)}, computed from, $\avg{|V_R|/V_T}$, for the sim6 model and its Gaia-like mocks at three different times ($2$, $3$ and $6$ Gyr). The vertical and horizontal dimension lines denote the offsets between the mock and true measurements in the dipole strength ($S_{\rm dipole}$) and the dipole extent ($R_{\rm dipole,70}$), respectively.}
    \label{fig:fourier_mocks}
\end{figure}

 Fig.~\ref{fig:sim6mocks} presents the face-on maps of the stellar density, mean radial velocity ($\avg{V_R}$) and the ratio $\avg{|V_R|/V_T}$, calculated from the \textit{Gaia}-like mock constructed for the sim6 simulation model at different timesteps, $t=2$, $t=3$ and $t=6$ Gyr. These maps mimic a Solar-like observer in \textit{Gaia}-like observational scenario, where only a part of the Galactic disc is visible \citep{Everalletal.2022,Cantat-Gaudin2023}. Despite such incomplete spatial coverage, the characteristic kinematic signatures remain clearly identifiable. The $\avg{V_R}$ map exhibits the characteristic quadrupole feature along with the $\avg{|V_R|/V_T}$ map, which shows the dipole structure. As expected, the selection function used to create \textit{Gaia}-like mocks introduces incomplete spatial coverage and increases the noise, in both $\avg{V_R}$ and  $\avg{|V_R|/V_T}$ distributions (see middle and right panels in Fig.~\ref{fig:sim6mocks}).

\par
Next, to quantify the azimuthal asymmetry of the $\avg{|V_R|/V_T}$ field, we employed a spatial binning technique in the Fourier decomposition, where we first calculated the quantity $(q_j=|V_{R,j}|/V_{{\rm T},j})$ for each $j$th particle, where $V_{R,j}$ and $V_{{\rm T},j}$ denote the cylindrical radial velocity and total velocity magnitude, respectively. We then constructed a two-dimensional spatial grid in the $(x-y)$ plane and calculated the mean value of this quantity in each occupied cell, $k$, using 
\begin{equation} 
\bar q_k=\frac{1}{N_k}\sum_{j\in k}\frac{|V_{R,j}|}{V_{{\rm T},j}}\,.
\end{equation}
\noindent The azimuthal Fourier coefficient in a given radial bin, $b$, is subsequently calculated using the bin centers of the occupied spatial cells as
\begin{equation} 
A_m/A_0(R_b)=
\frac{\sum_{k\in b}\bar q_k e^{im\phi_k}}
{\sum_{k\in b}\bar q_k}\,,
\end{equation}
\noindent where $\phi_k$ is the azimuthal angle of the cell centre and the summation extends over all occupied cells within the radial bin. The corresponding Fourier amplitude ($|A_2/A_0(R_b)|$) and phase ($\varphi_2(R_b)=\arg[A_2/A_0(R_b)]/2$) for the $m$ = 2 Fourier mode were calculated accordingly.
We adopt spatial binning prior to the Fourier decomposition to construct a spatially averaged representation of the dipole quantity. This effectively combines the contributions of individual particles within each spatial cell, reducing sensitivity to local particle-level fluctuations and stochastic variations associated with finite particle sampling. This removes the direct dependence of Fourier decomposition on local particle number variations ensuring that each spatial cell contributes equally.

The Fourier decomposition was subsequently performed on the \textit{Gaia}-like mock datasets to obtain the corresponding amplitude of the dipole structure as shown in Fig.~\ref{fig:fourier_mocks} (see left panels). For direct comparison, we also showed the corresponding radial profiles of the $m=2$ Fourier moments for the $\avg{|V_R|/V_T}$ distribution, calculated using the same binning technique for the original simulation with all the stellar particles. The visual inspection of Fig.~\ref{fig:fourier_mocks} reveals clearly that observational selection function and the uncertainties modify the radial variation of the $m=2$ Fourier amplitude (for $\avg{|V_R|/V_T}$ distribution), producing offsets relative to the radial variation obtained using all the stellar particles (i.e. the true values). To elaborate, the peak in the $m=2$ Fourier amplitude gets systematically displaced towards the outer region when compared with the true value. This results in a systematic overestimation for the $S_{\rm dipole}$. The fluctuations in $S_{\rm dipole}$ influences the determination of \(R_{\rm dipole}\) (see sec.~\ref{sec:correlation_properties_length}). The resulting outward displacement of the peak therefore limits our ability to reliably constrain the radial extent of the dipole signal (\(R_{\rm dipole}\)). Similarly, we also show the radial variation of the phase angles of the $m=2$ Fourier moments for the $\avg{|V_R|/V_T}$ distribution, calculated from  \gaia-like mock datasets at three different timesteps, in Fig.~\ref{fig:fourier_mocks} (see right panels). Although the bar was oriented at approximately \(28^\circ\) in all three cases, the corresponding phase profiles of the mock datasets do not consistently recover this orientation. Thus, the \gaia-like mocks overestimated the orientation of the dipole by more than $\sim50$ percent.
\par
\begin{figure*}
    \centering
    \includegraphics[width=1\linewidth]{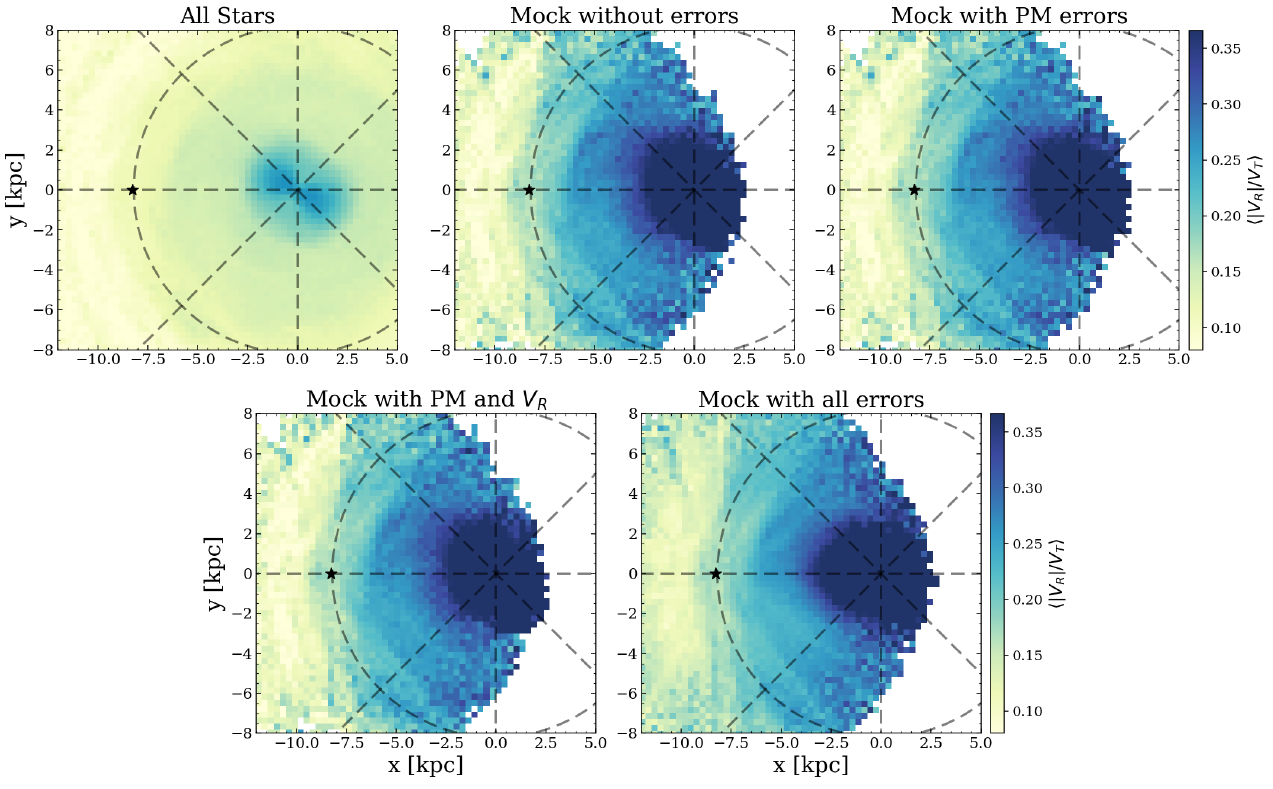}
    \caption{\textit{Investigating the effects of varying uncertainties:} Distribution of $\avg{|V_R|/V_T}$ in the $(x-y)$ plane for the \textit{Gaia}-like mock dataset at $t$ = 3 Gyr, showcasing how the observed dipole signature is affected by the uncertainties in proper motion, radial velocity $\left(V_R\right)$, and the parallax. The \textit{top left} panel is for stars in the snapshot with no uncertainties and magnitude cut while the \textit{top middle} panel shows the magnitude limited $G\leq$ 15.5 mock dataset with no errors. The \textit{top right} panel and the \textit{bottom left} show the mock datasets with only proper motion (PM) uncertainty and both the PM and radial velocity uncertainties, respectively. The \textit{bottom right} panel shows the mock dataset resampled according to the errors in the \textit{Gaia} DR3 RGB subsample (see section \ref{sec:MW_dataset}). For further details, see sect. \ref{sec:gaia_like_testing}.}
    \label{fig:mock_errors}
\end{figure*}

 
Lastly, we examine the dominant source of error while calculating the properties of the dipole in the $\avg{|V_R|/V_T}$ distribution from our \gaia-like mock datasets. To this end, we first chose the mock dataset corresponding to $t = 3\Gyr$. Next, we incorporated the uncertainties of different observable quantities (e.g. parallax, proper motion, radial velocity) in a sequential order rather than including all the uncertainties altogether. This approach, similar to \citet{Ghoshetal.2025}, will directly help to identify the dominant source of error. This is shown in Fig.~\ref{fig:mock_errors}. A mere visual inspection reveals that the inclusion of the effect of dust extinction (via applying the magnitude cut), affects the existing dipole pattern in $\avg{|V_R|/V_T}$ in the following ways : the dipole pattern gets less non-axisymmetric and the values of $\avg{|V_R|/V_T}$ increase in the central region. We checked that the magnitude-cut essentially masks the stars in the central region and close to mid-plane ($z=0$). Once we start excluding the stars in the central region and closer to the mid-plane, both the values of $|V_R|$ and $V_T$ decrease. However, the values of $V_T$ decrease at a faster way than the decrease in the values of $|V_R|$; thereby increasing the value of the ratio $\avg{|V_R|/V_T}$ (compare the two top left panels in Fig.~\ref{fig:mock_errors}). The inclusion of uncertainties in proper motion and radial velocity does not alter much the corresponding dipole pattern. We find that another noticeable effect
from observational errors comes from the uncertainty in parallax which further modifies the orientation of the dipole pattern in the mock dataset. 
%
\par 
To conclude, the \gaia-like uncertainties and the extinction due to dust, present in our \gaia-like mock datasets, hinders recovering the true values of the dipole properties in the model; thereby affecting recovering the true values of bar properties as well. More importantly, the saturation of values of $S_{\rm dipole}$, $R_{\rm dipole}$, and the orientation (when calculated from \gaia-like mock datasets) to an almost constant value, irrespective of the true values of these quantities, essentially indicates to the possibility that these are mostly due to manifestation of  \gaia-like uncertainties and the extinction due to dust rather than due to intrinsic kinematic effect of the bar. Thus, the dipole feature in the $\avg{|V_R|/V_T}$ distribution, in presence of  \gaia-like uncertainties and dust extinction, no longer remains a robust kinematic diagnostic to constrain the properties of the underlying bar in the density distribution. Upcoming \gaia\ DR4, with improved systematics and more accurate parallax measurement, can thus be crucial to investigate the robustness of the dipole feature in constraining the bar properties in the MW.

\section{Summary and future direction}
\label{sec:conclusion}
\indent In summary, we investigated the formation and the temporal evolution of the dipole feature in the $\avg{|V_R|/V_T}$ distribution excited by an $m$ = 2 stellar bar. We also carried out a thorough analysis to test whether the dipole feature can be used as a robust kinematic diagnostic to put constraints on the bar properties and whether it performs better than the quadrupole in the $\avg{V_R}$ distribution in this regard. To achieve that, we used a suite of $N$-body models (which contains both thin and thick disc components) as well as a sample of barred MW/M31 galaxies from the TNG50 cosmological simulations. Lastly, we investigated the possibility of constraining the MW's bar properties from the dipole feature in the stellar $\avg{|V_R|/V_T}$ field. Our main findings are listed below.

\begin{itemize}
\renewcommand\labelitemi{--}
    \item The dipole signature in the $\avg{|V_R|/V_T}$ field is always associated with a prominent stellar bar. We further carried out a quantitative analysis of the strength and the extent of the dipole via the Fourier decomposition of the associated velocity field. The characteristic quantities i.e. the strength and the length of the dipole are strongly correlated with that of the stellar bar. Additionally, the orientation of the dipole in the stellar kinematic map robustly captures the bar orientation in the density distribution. These trends held true, irrespective of the stellar tracer population, in all of the barred models used in this work.
    \item We examined the radial phase variation of the Fourier coefficient, $\varphi_2$, of the dipole feature for dynamical scenarios with prominent bar+spiral configuration. The $\avg{|V_R|/V_T}$ signal was found to be dominant in the bar region. The phase remains approximately constant within the bar region, and only begins to vary systematically beyond the bar along the spiral structure. Thus the $R_{\rm dipole,\varphi_2}$, provides a robust estimate of the dipole extent and through it's correspondence with the extent of the bar, can be used to constrain the bar properties with reduced contamination from the spiral structure.
    \item In the case of a hypothetical observer at a solar-like vantage point (but without \gaia-like uncertainties), we considered only half of the disc to investigate how robustly the dipole signature can trace the bar properties. We found that the Fourier profiles were remarkably recovered, including both the characteristic $A_2/A_0$ peak profile and the approximate constancy of the $\varphi_2$ within the bar region for a range of orientations.
    \item In \textit{Gaia}-like mock datasets, both the strength and the extent of the dipole feature get systematically overestimated. Similarly, orientation of the dipole get affected due to the \gaia-like uncertainties and dust extinction; thereby making the dipole feature less trusted kinematic diagnostic to constrain the bar properties in the MW. We further checked that the dominant source of the errors is due to the dust extinction and the uncertainties in the parallax measurement.  
\end{itemize}

In conclusion, the dipole pattern in the $\avg{|V_R|/V_T}$ distribution can serve as a robust kinematic diagnostic to constrain the bar properties (strength, extent and orientation with respect to the Sun), in absence of any observational uncertainties. We further demonstrated that for \gaia\ DR3-like uncertainties hinder one to derive the true bar properties via dipole pattern in the $\avg{|V_R|/V_T}$ distribution, with the dominant source of uncertainty coming from the parallax measurement. We mention that the upcoming \gaia\ DR4 will greatly improve the uncertainties and systematic biases. To elaborate, the uncertainties in the parallax measurement (for $5 < G < 15.5$) will improved by a factor of 2 and more. Similarly, the uncertainties in the proper motion measurement (for $5 < G < 15.5$) will improved by a factor of 4 or more. The anticipated radial velocity error (for $5 < G < 15.5$) will be less than or equal to $1 \kms$ \footnote{For further details, see \url{https://zenodo.org/records/21311316}}. With this improved uncertainty and suppressed systematic errors in \gaia\ DR4 and an improved dust extinction curve, it will be worthwhile to revisit reliability of the dipole pattern in the $\avg{|V_R|/V_T}$ distribution to constrain the bar properties in the MW.

\section*{Acknowledgement}
 S.G. acknowledges funding from the IIT-Indore, through a Young Faculty Research Seed Grant (project: `INSIGHT'; IITI/YFRSG/2024-25/Phase-VII/02). S. G. thanks Taavet Kalda for useful discussion in creating the Gaia mock datasets from simulations.

 \section*{Data Availability}
\noindent The data underlying this article will be shared on request to P.D.M. (paola.dimatteo@obspm.fr).

\bibliography{my_ref}
\bibliographystyle{mnras}

\appendix

\section{Key structural parameters for the equilibrium models}
\label{appen:key_param}

\begin{table*}
\centering
\caption{Key structural parameters for the equilibrium models.}
\begin{tabular}{cccccccccccc}
\hline
\hline
 Model$^{(1)}$ & $R_{\rm d, thin}$$^{(2)}$ & $R_{\rm d, inter}$$^{(3)}$ & $R_{\rm d, thick}$$^{(4)}$ & $z_{\rm {d, thin}}$$^{(5)}$ & $z_{\rm {d, inter}}$$^{(6)}$ & $z_{\rm {d, thick}}$$^{(7)}$ & $M_{\rm thin}$$^{(8)}$ & $M_{\rm inter}$$^{(9)}$ & $M_{\rm thick}$$^{(10)}$ & $M_{\rm dm}$$^{(11)}$ & $\tau_{\rm bar}$$^{(12)}$ \\
\\
 & (kpc) & (kpc) & (kpc) & (kpc) & (kpc) & (kpc) & ($\times 10^{11} M_{\odot}$) & ($\times 10^{11} M_{\odot}$) & ($\times 10^{11} M_{\odot}$) & ($\times 10^{11} M_{\odot}$) & ($\Gyr$) \\
\hline
rthickS0.1 & 4.7 & - &   2.3 & 0.3 & - & 0.9 & 0.9 & - & 0.1 & 1.6 & 1.35 \\
rthickE0.1 & 4.7 & - &  4.7 & 0.3 & - & 0.9 & 0.9 & - & 0.1 & 1.6 & 1.33 \\
rthickG0.1 & 4.7 & - &  5.6 & 0.3 & - & 0.9 & 0.9 & - & 0.1 & 1.6 & 1.40  \\
rthickS0.3 & 4.7 & - &  2.3 & 0.3 & - & 0.9 & 0.7 & - & 0.3 & 1.6 & 0.88 \\
rthickE0.3  & 4.7 & - &  4.7 & 0.3 & - & 0.9 & 0.7 & - & 0.3 & 1.6 & 1.38 \\
rthickG0.3  & 4.7 & - &  5.6 & 0.3 & - & 0.9 & 0.7 & - & 0.3 & 1.6 & 1.53 \\
rthickS0.5  & 4.7 & - &  2.3 & 0.3 & - & 0.9 &0.5 & - & 0.5 & 1.6 & 0.45  \\
rthickE0.5  & 4.7 & - &  4.7 & 0.3 & - & 0.9 & 0.5 & - & 0.5 & 1.6 & 1.30 \\
rthickG0.5  & 4.7 & - &  5.6 & 0.3 & - & 0.9 & 0.5 & - & 0.5 & 1.6 & 1.75  \\
rthickS0.7  & 4.7 & - &  2.3 & 0.3 & - & 0.9 & 0.3 & - & 0.7 & 1.6 & 1.25 \\
rthickE0.7  & 4.7 & - &  4.7 & 0.3 & - & 0.9 & 0.3 & - & 0.7 & 1.6 & 1.55 \\
rthickG0.7 & 4.7 & - &  5.6 & 0.3 & - & 0.9 &  0.3 & - & 0.7 & 1.6 & 1.80\\
\hline
sim6 & 4.8 & 2 & 2 & 0.15 & 0.3 & 0.6 &  0.44 & 0.26 & 0.17 & 3.7 & 0.74\\
\hline
\end{tabular}
\newline{
(1) Name of the model; (2) scale length of the thin disc; (3) scale length of the intermediate disc (if present); (4) scale length of the thick disc; (5) scale height of the thin disc; (6) scale height of the intermediate disc (if present); (7) scale height of the thick disc; (8) mass of the thin disc; (9) mass of the intermediate disc (if present); (10) mass of the thick disc; (11) mass of the dark matter halo; (12) bar formation epoch.}
\label{table:key_param}
\end{table*}

The key structural parameters for the equilibrium configurations of the thin+thick models as well as the sim6 are provided in Table \ref{table:key_param}. The thin+thick models have a diverse geometric configurations and structural properties; thereby making this suite of simulations ideal to test the robustness and reliability of the dipole pattern in the $\avg{|V_R|/V_T}$ distribution as a kinematic diagnostic to measure the bar properties. The epoch of bar formation ($\tau_{\rm bar}$) is defined as the the time when the bar strength $S_{\rm bar}$ crosses the value of 0.2 for the last time and for which the corresponding Fourier phase ($\varphi_2$) remains constant within the bar region.

\section{Temporal variation of dipole properties}
\label{appen:dipole_temporal}

\begin{figure*}
    \centering
    \includegraphics[width=0.8\linewidth]{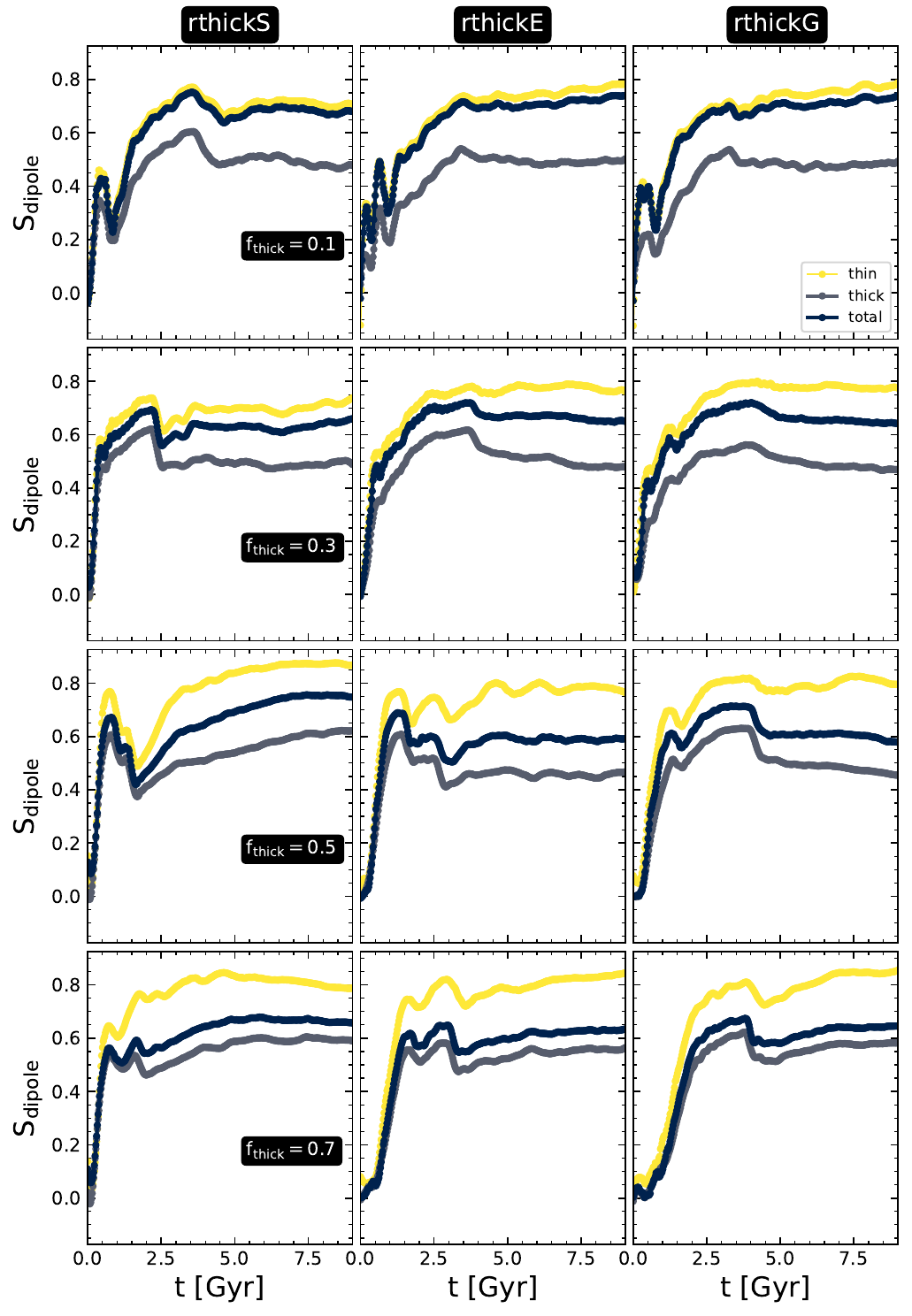}
    \caption{Evolution of the dipole strength, $S_{\rm dipole}$ with time $t$, for the thin (yellow), thick (grey), and total (navy) stellar particles for the rthickS (\textit{left panel}), rthickE (\textit{middle panel}) and the rthickG (\textit{right panel}) models. The rows correspond to thick-disc mass fractions, $f_{\rm thick}$ = 0.1, 0.3, 0.5 and 0.7, from top to bottom. The dipole strength is shown for the full duration of the simulation ($t$ = 9 Gyr).}
    \label{fig:Sdipole}
\end{figure*}

In Fig.~\ref{fig:Sdipole}, we show the temporal evolution of the strength of the dipole, $S_{\rm dipole}$, for all 12 thin+thin models, separately calculated for the thin, thick, and total stellar particles. The temporal evolution of $S_{\rm dipole}$ shows a rapid initial growth, during the early stages of the bar formation, subsequently saturating with only moderate fluctuations persisting at later times. This trend remains true for all thin+thick models considered here. In addition, across all models, the thin disc exhibits a stronger signature of the dipole structure than that of the thick disc. This behaviour is analogous to that of the stellar bar itself \citep[for details, see][]{Fragkoudietal.2017, Ghoshetal.2023}. The higher thick disc fraction models also exhibit stronger temporal fluctuations.

\section{Correlations among different lengths estimators}
\label{appen:length_estimators_length}

Here, we assess the robustness of the characteristic extent of the kinematic diagnostics, namely, the $m=2$ dipole feature in the $\avg{|V_R|/V_T}$ distribution and the $m=4$ quadrupole pattern in the $\avg{V_R}$ distribution, by comparing the different independent estimators that we mentioned in the section \ref{sec:correlation_properties_length}. 
\par
\begin{figure*}
    \centering
    \includegraphics[width=0.8\linewidth]{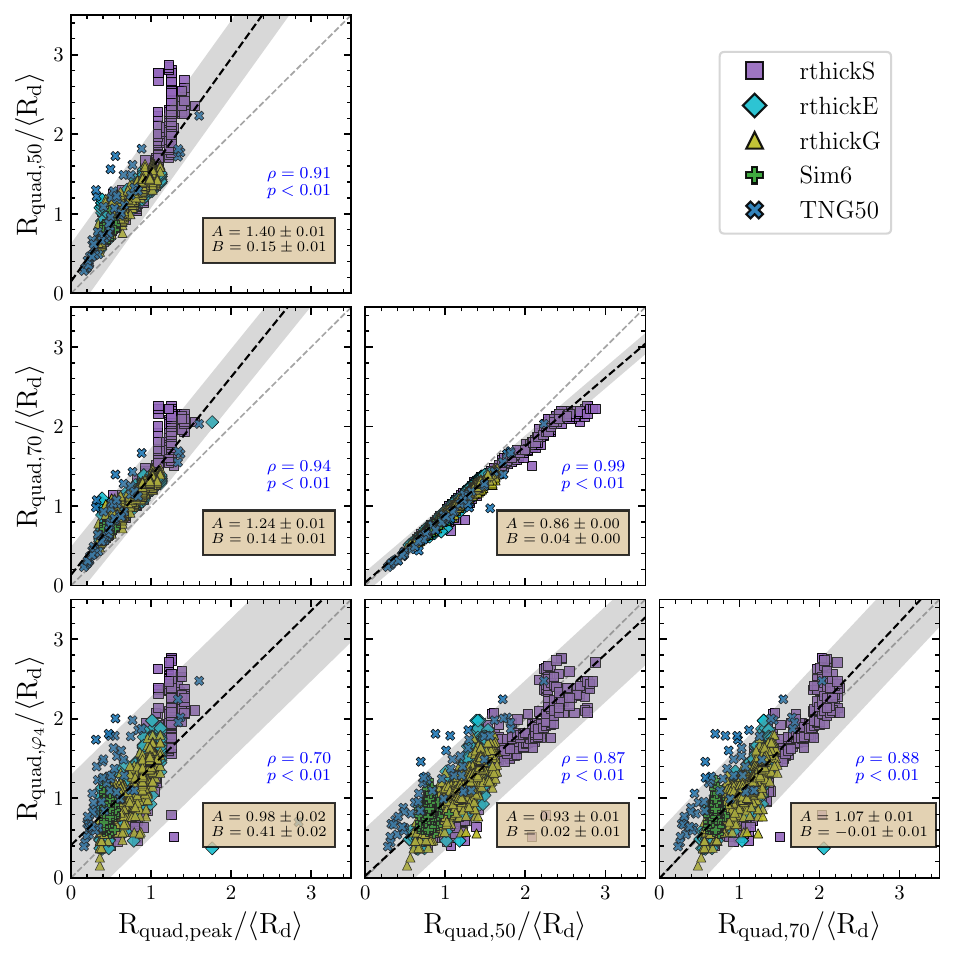}
    \caption{Comparing the different methods of quantifying the quadrupole length across all isolated thin+thick models and the TNG50 barred galaxies (see the legend) with each other. For details of the quadrupole measurement methods, see Sect- \ref{sec:quadrupole_investigation}. In each case, a straight line of the form $Y = AX+B$ is fitted (black dashed line) and the corresponding best-fit parameters are quoted in each sub-panel. In addition, in each case, the Pearson correlation ($\rho$) and p-value ($p$) are computed and quoted in each sub-panel. The grey dashed line in each sub-panel denotes the one-to-one correspondence, while the grey shaded region denotes the 5-$\sigma$ scatter around the best-fit line.}
    \label{fig:quad_lengths}
\end{figure*}

 
Fig.~\ref{fig:quad_lengths} exhibits pairwise correlations between the various estimators of the extent of the quadrupole feature. All of them exhibit strong positive correlations with a Pearson correlation $\rho >0.75$. Additionally, we fitted a straight line of the form $Y = AX+B$ for each pair. The pairwise correlation study when involving the values of $\rm{R_{quad,peak}}$, show scattered points around the best-fit straight line. We mention that the measurement of $\rm{R_{quad,peak}}$ depend on the peak value of the $m=2$ Fourier coefficient (in the $\avg{|V_R|/V_T}$ distribution). In most of our thin+thick models, these peaks do not move appreciably to radially outer region (as also can be judged from Fig.~\ref{fig:fourier_profile}); thereby fixing the value of $\rm{R_{quad,peak}}$.  
\par
\begin{figure*}
    \centering
    \includegraphics[width=0.8\linewidth]{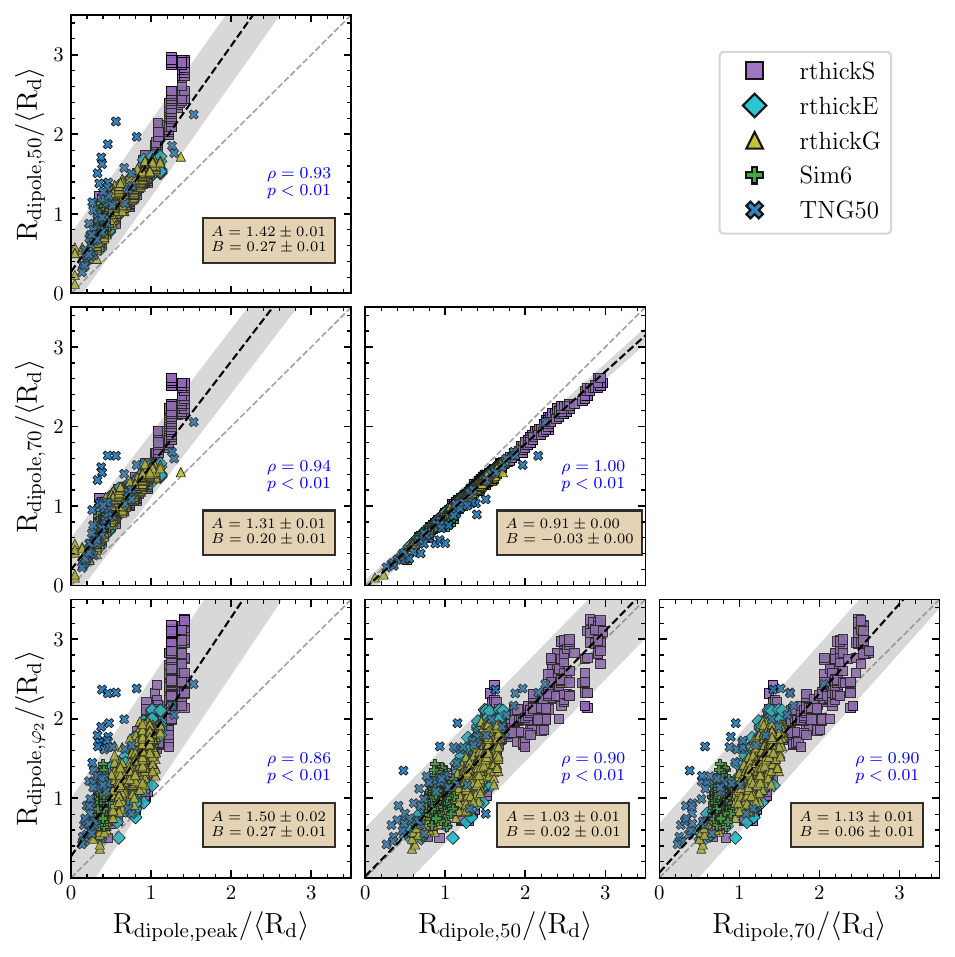}
    \caption{Comparing the different methods of quantifying the dipole length across all isolated thin+thick models and the TNG50 barred galaxies (see the legend) with each other. For details of the dipole measurement methods, see Sect- \ref{sec:quadrupole_investigation}. In each case, a straight line of the form $Y = AX+B$ is fitted (black dashed line) and the corresponding best-fit parameters are quoted in each sub-panel. In addition, in each case, the Pearson correlation ($\rho$) and p-value ($p$) are computed and quoted in each sub-panel (see top left). The grey dashed line in each sub-panel denotes the one-to-one correspondence, while the grey shaded region denotes the 5-$\sigma$ scatter around the best-fit line.}
    \label{fig:dipole_lengths}
\end{figure*}

 
Similarly, Fig.~\ref{fig:dipole_lengths} exhibits pairwise correlations between the various estimators of the extent of the dipole in the $\avg{|V_R|/V_T}$ field. All of them exhibit strong positive correlations with a Pearson correlation $\rho >0.75$. In addition, we fitted a straight line of the form $Y = AX+B$ for each pair. The pairwise correlation study when involving the values of $\rm{R_{dipole,peak}}$, show scattered points around the best-fit straight line, similar to the case for the quadrupole (see the discussion above). Furthermore, the Pearson correlation study involving $R_{\rm dipole, \varphi_4}$ shows (slightly) larger degree of correlation and lesser scatter around the best-fit straight line (as compared to the case of quadrupole).

\bsp
\label{lastpage}

\end{document}